\documentclass[aps,prl,reprint,amsmath,amssymb,longbibliography,secnumarabic]{revtex4-1}
\usepackage{graphicx}
\usepackage{bm}
\usepackage{color}
\usepackage[colorlinks=true,linkcolor=blue,citecolor=blue,urlcolor=blue]{hyperref}
\hypersetup{pdftitle={Exact Reversibility of Bipartite Mixed-State Entanglement in Arbitrary Dimensions: Generic Classification and Sharp Thresholds},
 pdfauthor={Wei Song and Xiao-Lan Zong},
 pdfsubject={Reversible entanglement conversion and purification recovery},
 pdfkeywords={entanglement, mixed states, local operations and classical communication, separable operations}}
\newcommand{\Tr}{\operatorname{Tr}}
\newcommand{\ran}{\operatorname{ran}}
\newcommand{\supp}{\operatorname{supp}}
\newcommand{\QQ}{\mathcal Q}
\newcommand{\RR}{\mathcal R}
\newcommand{\OO}{\mathcal O}
\newcommand{\CC}{\mathbb C}
\newcommand{\LU}{\mathrm{LU}}
\newcommand{\SEP}{\mathrm{SEP}}
\newcommand{\LOCC}{\mathrm{LOCC}}
\newcommand{\ket}[1]{\lvert #1\rangle}
\newcommand{\bra}[1]{\langle #1\rvert}
\newcommand{\proj}[1]{\ket{#1}\bra{#1}}
\newcommand{\partitle}[1]{\emph{#1.---}\ignorespaces}
\newcommand{\paperdoi}[2]{\href{https://doi.org/#1}{#2}}

\newcommand{\tc}[1]{\textit{#1}\enspace}
\newcommand{\diag}{\operatorname{diag}}
\newcommand{\GL}{\mathrm{GL}}
\newcommand{\U}{\mathcal U}
\newcommand{\vecr}{\operatorname{vec}_{\mathrm r}}

\newcommand{\proofend}{\unskip\nobreak\hspace{0.6em}\hfill
  \mbox{\(\square\)}\par}
\begin{document}

\let\SMauthor\author
\let\SMaffiliation\affiliation

\makeatletter
\let\auto@bib@innerbib\@empty
\let\write@bibliographystyle\relax
\makeatother

\title{Exact Reversibility of Bipartite Mixed-State Entanglement in Arbitrary Dimensions: Generic Classification and Sharp Thresholds}

\author{Wei Song}
\email{wsong1@mail.ustc.edu.cn}
\affiliation{School of Physics and Materials Engineering, Hefei Normal University, Hefei 230601, China}
\author{Xiao-Lan Zong}\email{zxl@hfnu.edu.cn}
\affiliation{School of Physics and Materials Engineering, Hefei Normal University,
Hefei 230601, China}

\begin{abstract}
Even if two entangled states can be interconverted via LOCC, locality can still cause irreversible loss of quantum information. We construct a family of pairs of full-rank entangled states such that, within each pair, the joint entropies and the two marginal entropies are respectively equal. As the dimension of one party's system grows, any exact forward LOCC conversion loses almost all of the mutual information between the system and the purifying reference system. Under LOCC, the minimum loss grows logarithmically with the dimension, whereas under joint operations it tends to two bits. Even if a small fixed error is allowed, the difference between the two remains unbounded. For an arbitrary finite-dimensional system and any given spectrum, we give a complete classification of the reversible target states for almost all entangled input states. At fixed rank, almost all entangled states can recover their purification via any reversible target state. Whether a reversible conversion can go beyond the local unitary orbit depends on an exact dimension threshold. If some positive eigenvalue in the spectrum has sufficiently high degeneracy, then for almost all entangled states with that spectrum, any reversible conversion beyond the local unitary orbit necessarily causes information loss.
\end{abstract}
\maketitle

If two quantum states can be interconverted via local operations and classical communication (LOCC), then every entanglement monotone takes the same value on the two states.
If Alice and Bob can convert $\rho$ into $\sigma$ and then convert it back into $\rho$,
can they simultaneously recover the purification of $\rho$ without access to the reference system $Z$?

For pure states, Nielsen's criterion~\cite{Nielsen} shows that
two states that can be interconverted must be locally unitarily (LU) equivalent.
In an $m\times m$ system, de Vicente~\cite{deVicente} proved that
the same conclusion holds for states with Schmidt number $m$~\cite{Schmidt}.
For a system consisting of two qutrits, if two entangled states can be interconverted but are not LU equivalent,
then each contains an entangled block of the same weight, and these two entangled blocks are LU equivalent to each other~\cite{Song}.

In the $4\times2$ example given by de Vicente~\cite{deVicente},
a mixed state can be reversibly converted into a pure state. Even if joint operations are allowed,
the resulting pure state must be completely decoupled from $Z$.
For two full-rank states, by contrast, the locality constraint alone may cause information loss.
Unused levels can be used to record which embedding was employed.
If occupied levels are to be reused, almost all of the mutual information between the system and $Z$ may be lost.

\partitle{Two notions of reversibility}
We consider only single-copy quantum states on $\CC^m\otimes\CC^n$, where $2\le m\le n$, without catalysts. The decoder receives only $AB$. For a class of channels $\mathcal C$, if there exist deterministic channels $F,R\in\mathcal C$ satisfying
\begin{equation}
       F(\rho)=\sigma,\qquad R(\sigma)=\rho ,
       \label{eq:return}
\end{equation}
then we write $\sigma\in\RR_{\mathcal C}(\rho)$. If one can further choose such a pair of channels so that the entanglement fidelity~\cite{Schumacher} equals $1$, namely
\begin{equation}
 F_e(\rho,RF)=\langle\Psi_\rho|(RF\otimes\mathrm{id}_Z)
   (\proj{\Psi_\rho})|\Psi_\rho\rangle=1,
 \label{eq:pur}
\end{equation}
then we write $\sigma\in\QQ_{\mathcal C}(\rho)$. Here $\ket{\Psi_\rho}$ is a purification of $\rho$. By the Schmidt decomposition with respect to the partition $AB|Z$, this condition is equivalent to $RF$ leaving every operator supported on $C=\supp\rho$ invariant~\cite{KL}. For LOCC, the subscript is omitted.

\partitle{Classification of reversible transformations}
Let $\OO_{\LU}$ denote the local unitary orbit of $\rho$; then
$\OO_{\LU}\subseteq\QQ\subseteq\RR$.
Let $D=mn$, and define
\begin{equation}
 r=\operatorname{rank}\rho,\qquad
 s=\min_{\lambda>0}\operatorname{rank}(\rho-\lambda I).
 \label{eq:ranks}
\end{equation}
Then $D-s$ is the maximum multiplicity among all positive eigenvalues.
For any fixed spectrum of the input state, under the Haar measure,
for almost all eigenbases for which $\rho$ is entangled, we have
\begin{equation}
 \begin{aligned}
  \OO_{\LU}\subsetneq\QQ &\iff 2mr\le n,\\
  \QQ\subsetneq\RR &\iff ms<n .
 \end{aligned}
 \label{eq:criteria}
\end{equation}
These two conditions are mutually exclusive.
For reversible target states outside the LU orbit, in the first case
the purification of the initial state can be recovered via every such target state, whereas in the second case it cannot be recovered via any of them.
If neither condition holds, then $\RR=\OO_{\LU}$.
For these inputs, every reversible target state with the same spectrum as $\rho$ must be LU equivalent to $\rho$.

Separable channels (SEP) are channels with a product Kraus representation.
Although SEP outperforms LOCC in some tasks~\cite{CD},
relaxing LOCC to SEP here does not enlarge $\QQ$ or $\RR$.
One message from Bob to Alice suffices per conversion.

At fixed rank, with respect to the Hilbert--Schmidt volume measure,
$s=D-1$ holds almost everywhere, and hence $\QQ=\RR$ for almost all entangled input states.

For an \emph{arbitrary} $\rho$, let $a_\rho=\operatorname{rank}\rho_A$
and $b_\rho=\operatorname{rank}\rho_B$. Then
\begin{equation}
 \QQ(\rho)=\OO_{\LU}(\rho)\iff 2a_\rho>m\ \text{and}\ 2b_\rho>n .
 \label{eq:local}
\end{equation}
This criterion holds for SEP, LOCC, and one-way LOCC in either communication direction.
If the dimension of the support space of one party's marginal state does not exceed half the dimension of that party's local space,
that party can isometrically embed this support space, with equal probability, into one of two mutually orthogonal subspaces.
During decoding, it suffices to read out the embedding label and apply the corresponding inverse map to recover the purification of the initial state. Conversely, since the rank of the output state is twice that of the initial state,
the purification of the output state cannot be recovered via $\rho$.

\partitle{What the parties can replace}
Let $p=\lceil n/m\rceil$ and $q=\min(r,s)$.
When $q\ge p$, Eq.~(\ref{eq:criteria}) gives $\RR=\OO_{\LU}$.
When $q<p$, there exists an eigenvalue $\lambda$ of multiplicity $D-q>D/2$,
and $\lambda=0$ if and only if $r<p$.
Expanding the remaining $q$ eigenvectors in a basis of Alice,
the resulting $b=mq<n$ vectors on Bob's side are almost surely linearly independent.
Let $\mathcal B$ be the subspace they span. Then
\begin{equation}
 \rho=t\tau\oplus(1-t)\eta,\qquad 1-t=m(n-b)\lambda ,
 \label{eq:split}
\end{equation}
where $\tau$ is an entangled state on $\CC^m\otimes\mathcal B$,
and $\eta$ is the maximally mixed state on $\CC^m\otimes\mathcal B^\perp$.
All reversible target states have exactly the following form:
\begin{equation}
 \sigma=t\sum_{j=1}^{\ell}w_j V_j\tau V_j^\dagger+(1-t)\zeta .
 \label{eq:target}
\end{equation}
Here $w_j>0$, $\sum_jw_j=1$, and $V_j=U_j\otimes W_j$,
where $U_j$ are unitary operators and $W_i^\dagger W_j=\delta_{ij}I_b$.
The entangled block is distributed over several mutually orthogonal subspaces on Bob's side, and its total weight remains $t$.
When $t=1$, the last term disappears, and $\ell b\le n$.
Otherwise $\ell b<n$, and $\zeta$ can be any separable state on the composite space formed by Alice's space and Bob's remaining levels.

Bob first distinguishes the two blocks. If he obtains $\tau$, he applies $W_j$ with probability $w_j$
and notifies Alice to apply $U_j$. If he obtains $\eta$, he randomly selects a term according to a product-state decomposition of $\zeta$,
communicates the result to Alice, and the two parties prepare their respective local states.
For the reverse conversion, the two parties apply the inverse maps of $V_j$ on the image spaces of the embeddings,
and prepare $\eta$ on their orthogonal complement.

When $\lambda=0$, a single embedding can be extended to a local unitary transformation.
Bob's space can accommodate two mutually orthogonal image spaces if and only if $2mr\le n$.
In this case Bob can use the unused levels to record the embedding label.
When $\lambda>0$ (i.e., $ms<n$), the remaining levels are already correlated with $Z$.
Replacing the marginal state of $\eta$ on Alice's side by a nonuniform full-rank state
increases the purity of the overall state while keeping the rank of $\rho$ unchanged.

\partitle{A reversible conversion on $2\times6$}
Pair Bob's six levels two by two and label the resulting groups $0,1,2$ in order. Let
$\ket\psi=(3\ket{00}+4\ket{11})/5$ and $\tau=I_4/8+\proj{\psi}/2$, and take
\begin{equation}
 \begin{aligned}
   \rho&=\tfrac12\tau\oplus\tfrac12(I_8/8),\\
   \sigma&=\tfrac14\tau\oplus\tfrac14\tau\oplus\tfrac12(I_4/4) .
 \end{aligned}
 \label{eq:example}
\end{equation}
Here $s=1$, and $ms<n$. Bob distributes $\tau$ uniformly over the first two groups of levels
and compresses $\eta=I_8/8$ onto the last group. Alice's marginal state remains unchanged.
For both $B$ and $AB$, the entropies of the two equally weighted normalized sector states increase and decrease by one bit, respectively,
and these changes cancel exactly. Both states are full-rank, but they have different spectra;
hence by Eq.~(\ref{eq:local}), the purification of the initial state cannot be recovered via LOCC.

Any SEP encoding channel $F$ that converts $\rho$ into $\sigma$ must compress $\eta$.
After partial transposition on Bob's side~\cite{Peres}, $\tau^\Gamma$ has only one
negative eigenvalue $-23/200$, whose corresponding eigenvector is
$\chi=(\ket{01}-\ket{10})/\sqrt2$.
The negativities of $\rho$ and $\sigma$ are both $\nu=23/400$~\cite{VW}.
Let $P$ be the projection onto the singlet at the input, and let $Q$ be the projection onto the subspace spanned by the two singlets at the output.

Taking the complex conjugate of the Bob-side factor in each Kraus operator
yields a channel $F^\#$ that maps $\rho^\Gamma$ to $\sigma^\Gamma$.
From the positive semidefiniteness of $\rho^\Gamma+\nu P$, we obtain
\begin{equation}
 \nu=-\Tr Q\sigma^\Gamma\le\nu\Tr QF^\#(P)\le\nu .
 \label{eq:singlet}
\end{equation}
On the zeroth group of levels at the input, write the restricted product Kraus operators of $F$ as
$F_i=A_i\otimes B_i$.
Both inequalities in the above expression are equalities, so every
$F_i^\#\chi=(A_i\otimes\bar B_i)\chi$
can be written as the tensor product of some label vector and $\chi$.
Let $X=A_i^\dagger A_i$,
$Y=(\bar B_i)^\dagger\bar B_i$, and $p_i=\|F_i^\#\chi\|^2$.
The unnormalized marginal state on Alice's side is $p_iI_2/2$,
whose determinant is $\det X\det Y/4$. Hence
$p_i=\sqrt{\det X\det Y}\le\Tr X\Tr Y/4$.
By completeness, summing both sides of the inequality over $i$ gives $1$,
so every term is an equality. When $p_i=0$, $F_i$ vanishes on the whole input block;
otherwise it is proportional to a product isometry.
Since $\chi$ has full Schmidt rank, when $p_i>0$,
both $\ran\bar B_i$ and $\ran B_i$ lie within groups $0$ and $1$ of the levels.
The weights of these two groups in $\sigma$ are already entirely contributed by $\tau$,
and hence necessarily $F(\tau)=\tau/2\oplus\tau/2$,
while $F(\eta)=I_4/4$ lies on group $2$ of the levels.

Let $S$ denote the von Neumann entropy in bits,
let $\Delta_Z(F)$ denote the loss of mutual information $I(AB{:}Z)$, and let $E$ denote the environment.
Since $ABZE$ is in a pure state and $S(\rho)=S(\sigma)$, we have~\cite{Mac}
\begin{equation}
 \Delta_Z(F)=I(E{:}Z)=S(E)\ge1 .
 \label{eq:bit}
\end{equation}
Indeed, for either block $x$, the triangle inequality for entropy gives
$S(E)_x\ge|S(F(x))-S(x)|=1$.
Concavity of entropy then yields the above lower bound.

Even if an arbitrary joint decoding channel $G$ on $AB$ is allowed,
the optimal entanglement fidelity is only
\begin{equation}
 \max_{F\in\SEP:\,F(\rho)=\sigma}\ \max_G
                  F_e(\rho,GF)=9/16.
 \label{eq:nine}
\end{equation}
Let $F_i,G_j$ be the Kraus operators of the two channels, respectively.
Then the Hilbert--Schmidt norm of the amplitude matrix $a(x)=(\Tr[xG_jF_i])_{ji}$ is
$\sqrt{F_e(x,GF)}$.
Since $\eta$ is compressed from eight dimensions to four dimensions,
we have $\|a(\eta)\|_2\le4/8$~\cite{FG}.
Since $\|a(\tau)\|_2\le1$, the triangle inequality gives
$\|a(\rho)\|_2\le3/4$.

\partitle{The cost of locality}
For any integer $c\ge2$, let $n=2(c+1)$,
$\tau=(1-1/c)\proj{\psi}+I_4/(4c)$, $\eta=I_{4c}/(4c)$,
and take $\rho=\tfrac12\tau\oplus\tfrac12\eta$.
In $\sigma$, place $\tau/(2c)$ on each of the first $c$ groups of levels $0,\ldots,c-1$,
and place $I_4/8$ on group $c$.
At this point $\rho=I/(8c)+(1-1/c)\proj{\psi}/2$, so $s=1$.

For exact forward conversion, the minimum loss of mutual information satisfies
\begin{equation}
 \begin{aligned}
 \min_{F\in\LOCC:\,F(\rho)=\sigma}\Delta_Z(F)&=\log_2 c,\\
 D_c=\min_{F:\,F(\rho)=\sigma}\Delta_Z(F)&\xrightarrow[c\to\infty]{} 2 .
 \end{aligned}
 \label{eq:localitygap}
\end{equation}
Here $D_c$ allows an arbitrary joint channel.
Every entangled input state with this spectrum has a corresponding target state.
For each such input, write the eigenvector $\ket\psi$ of its unique nondegenerate eigenvalue in Schmidt bases. Then
$\tau^\Gamma$ has one negative eigenvalue~\cite{HHH}.
By the preceding singlet argument, any SEP encoder must compress $\eta$
onto one group of levels. The entropies of the two normalized sector states change by $\pm\log_2 c$, respectively,
which yields the above lower bound.

Let $W_j$ isometrically embed one qubit into the $j$-th group of levels,
and let $T_{ij}=W_iW_j^\dagger$.
In the forward and reverse conversions, Bob uses the following Kraus operators, respectively:
\begin{equation}
 K_j=T_{j0}/\sqrt c+T_{c,j+1},\quad
 M_j=T_{0j}+T_{j+1,c}/\sqrt c
 \label{eq:coherent}
\end{equation}
where $0\le j<c$. By orthogonality,
$\sum_j K_j^\dagger K_j=\sum_j M_j^\dagger M_j=I_B$.
The forward conversion requires only a $c$-dimensional environment, and hence attains exactly the lower bound on the information loss.
From the amplitudes $\Tr[\rho(I_A\otimes M_iK_j)]=
\delta_{ij}(1+1/c)/(2\sqrt c)$,
taking $c=2$ gives Eq.~(\ref{eq:nine}).

To estimate $D_c$, first cyclically shift the output labels so that
$\omega=I_4/4$ lies on group $0$ of the levels.
The joint encoder keeps all labels unchanged.
On the remaining groups of levels, the encoder acts on an orthonormal basis of $\psi^\perp$
so that each basis state decays to $\ket\psi$ with probability $1-1/c$,
thereby converting $\omega$ into $\tau$.
On group $0$ of the levels, apply the corresponding Petz recovery~\cite{Petz},
with the two blocks sharing the same Kraus index.
The environment states obtained from the two blocks are identical, both diagonal matrices,
with one diagonal entry equal to $(1+3/c)/4$ and the other three equal to $(1-1/c)/4$.
The entropy of this environment state is less than two bits; therefore, in a $2\times10$ system,
the information loss of joint encoding is already strictly smaller than the minimum achievable by LOCC.

On the other hand, projecting the environment of an arbitrary exact joint encoder onto a unit vector
gives a contraction operator $K$ satisfying $K\rho K^\dagger\le\sigma$.
Since $K\rho K^\dagger$ is isospectral with
$\sqrt\rho K^\dagger K\sqrt\rho\le\rho$,
the minimax principle shows that, when $c\ge3$, the largest eigenvalue of the environment state is at most
$\sum_i\min\{\lambda_i(\rho),\lambda_i(\sigma)\}=(1+3/c)/4$,
where the eigenvalues are arranged in nonincreasing order.
Therefore $D_c\ge2-\log_2(1+3/c)$
(see Section~\ref{sm:sec:global} of~\cite{sm}).
Of the initial $4+S(\tau)+\log_2 c$ bits of mutual information,
optimal LOCC can retain only $4+S(\tau)$ bits,
whereas the fraction retained by joint encoding tends to $1$.

Take $\ket\psi$ from Eq.~(\ref{eq:example}).
Then any SEP channel $F$ satisfying $\tfrac12\|F(\rho)-\sigma\|_1\le\varepsilon$ obeys
\begin{equation}
 \Delta_Z(F)\ge
 \left(1-\frac{50}{9}\varepsilon-\frac{25}{12c}\right)
 \log_2 c-1.
 \label{eq:stability}
\end{equation}
Let $z$ be the total weight of $F(\eta)$ on the $c$ groups of levels carrying $\tau$.
By separability, on any one group of levels, the conditional expectation value of $\proj{\psi}$ is at most $16/25$.
Projecting within these $c$ groups of levels onto the orthogonal complement of $\ket\psi$,
the resulting total probability is at least $9z/50$ in $F(\rho)$,
whereas in $\sigma$ it is exactly $3/(8c)$.
Therefore $9z/50\le3/(8c)+\varepsilon$.

For a purification of $x$, the mutual-information loss is
$S(x)-S(F(x))+S(E)_x\ge0$.
If the input state consists of two orthogonal blocks with weights $t$ and $1-t$, respectively,
then by the entropy upper bound for the mixed output state and concavity of $S(E)$,
the total loss is no less than the weighted average of the losses of the two blocks.
Using $S(E)_\eta\ge S(\eta)-S(F(\eta))$, we obtain
$\Delta_Z(F)\ge2(1-t)[S(\eta)-S(F(\eta))]$.
Here $t=1/2$; eliminating the coherence between the two blocks gives
$S(F(\eta))\le3+z\log_2 c$, and substituting this yields Eq.~(\ref{eq:stability}).
This loss cannot be recovered by decoding.
Therefore, even if a fixed error $\varepsilon<9/50$ is allowed,
the difference in information loss between the two encoding methods still tends to infinity as $c$ grows.

\partitle{Recovery of the purification}
Let $\{K_i=A_i\otimes B_i\}$ be a complete set of product Kraus operators,
and write $p_i=\Tr(K_i xK_i^\dagger)$.
For a positive-probability branch ($p_i>0$), the output is $x_i=K_i xK_i^\dagger/p_i$,
and zero-probability branches ($p_i=0$) are omitted when taking averages.
On any branch, the ranks of the two marginal states cannot increase.
Assume that every positive-probability branch keeps these two ranks unchanged.
Let $a=\operatorname{rank}x_A$ and $g_A(x)=(\det_+ x_A)^{1/a}$,
where $\det_+$ denotes the product of all nonzero eigenvalues.
Take a purification of $x$, and compress $A_i^\dagger A_i$ and
$B_i^\dagger B_i\otimes I_Z$ onto the Schmidt supports on the two sides of the partition $A|BZ$,
denoting the resulting operators by $E_i,G_i$.
When $p_i>0$, taking determinants gives~\cite{Gour,GGour}
\begin{equation}
 \frac{p_i g_A(x_i)}{g_A(x)}=(\det E_i\det G_i)^{1/a}
 \le\frac{\Tr E_i\Tr G_i}{a^2}.
 \label{eq:det}
\end{equation}
Summing the right-hand side over all branches and using $\sum_i E_i\otimes G_i=I_{a^2}$,
we obtain $\sum_{i:p_i>0}p_i g_A(x_i)\le g_A(x)$.
The same conclusion holds for $g_B$.
If every positive-probability path eventually returns to $x$,
then the ranks of the two marginal states and the averages of $g_A,g_B$ remain unchanged at every step.
By the equality conditions of the AM--GM inequalities for the two partitions,
every positive-probability branch is proportional on the rectangular subspace
$\mathcal S(x)=\supp x_A\otimes\supp x_B$
to a product isometry.
Summing only over these branches, $\sum_i K_i^\dagger K_i$ already equals the identity operator on this subspace,
so all zero-probability branches vanish on the whole $\mathcal S(x)$.

In Eq.~(\ref{eq:pur}), every positive-probability path recovers the initial pure state on $ABZ$,
so every composite Kraus operator is proportional to the identity operator on $C$.
The normalized forward branches are therefore product isometries $V_i$ on $\mathcal S(\rho)$.
For any reverse Kraus operator $R_j$, $R_jV_i$ is either zero
or proportional to a product unitary operator that leaves every vector in $C$ invariant.
By completeness,
$V_i^\dagger V_k=\sum_j(R_jV_i)^\dagger R_jV_k$,
so the overlap operator $V_i^\dagger V_k$ and its adjoint act on $C$
as multiplication by scalars $z$ and $\bar z$, respectively.

Write $V_i^\dagger V_k=A\otimes B$, $P=A^\dagger A$, and $Q=B^\dagger B$.
Taking the complex conjugate of the Bob-side factor preserves completeness.
The original product unitaries that fix $C$ pointwise become,
after this transformation, operators commuting with $(\ket y\bra{y'})^\Gamma$, where $y,y'\in C$.
Therefore
\begin{equation}
 (P\otimes Q)y=|z|^2y,\quad
 [P\otimes\bar Q,(\ket y\bra{y'})^\Gamma]=0 .
 \label{eq:cross}
\end{equation}
Choose eigenbases of $P,Q$, and denote the corresponding eigenvalues by $\xi_u,\eta_v$.
By definition of the marginal supports, no row or column vanishes for all vectors in $C$.
Therefore, for any $u,t$, one can choose $y,y'\in C$
such that $y_{uv}\ne0$ and $y'_{st}\ne0$.
From the first equality we obtain $\xi_u\eta_v=\xi_s\eta_t=|z|^2$.
Using the conjugate basis on Bob's side and examining the $(ut,sv)$ matrix element of the commutator in the second equality,
we obtain $\xi_u\eta_t=\xi_s\eta_v$, and hence $(\xi_u\eta_t)^2=|z|^4$.
Thus $P\otimes Q=|z|^2 I$ on $\mathcal S(\rho)$.
If the ranks of both marginal states exceed half the dimensions of their respective local spaces,
then the ranges of the two embeddings have nonzero intersection on both Alice's and Bob's sides,
so the norms of the two local overlap operators are both $1$, i.e., $|z|=1$.
Hence the embeddings differ on $C$ by at most an overall phase,
and each can be extended to a local unitary transformation, proving Eq.~(\ref{eq:local}).\proofend

For almost all eigenbases, $a_\rho=m$ and $b_\rho=\min(n,mr)$,
which yields the first threshold condition in Eq.~(\ref{eq:criteria}).

\partitle{Ordinary reversibility}
If a complete set of product Kraus operators satisfies $\sum_i p_ix_i=x$,
we call this set a \emph{return} for $x$.
For the linear entropy $f(x)=1-\Tr x^2$, define
\begin{equation}
 v(x)=\min_{\mathrm{returns}}\sum_i p_i f(x_i).
 \label{eq:cost}
\end{equation}
By compactness, the minimum is attained (see Section~\ref{sm:sec:2} of~\cite{sm}).
If $v(x)=f(x)$, we call $x$ a minimal state. Since
$f(x)-\sum_i p_i f(x_i)=\sum_i p_i\Tr[(x_i-x)^2]$,
this condition is equivalent to every positive-probability branch of any return yielding $x$.
If there exists a nontrivial local projection on the marginal supports commuting with $x$, measuring this projection decomposes $x$
into two different states. Therefore, $x$ has local irreducibility on the support spaces of its marginals.

If $x$ is a minimal state and both marginals are full-rank,
then Eq.~(\ref{eq:det}) shows that every nonzero product Kraus operator in the forward and reverse conversions
is proportional to a product unitary.
Fixing any one reverse unitary operator shows that all positive-probability forward branches yield the same output state.

Choose a set of Kraus operators that attains $v(\rho)$, and apply it twice consecutively to $\rho$.
Merging the branches according to the second measurement outcome $i$ gives $p_ix_i$.
By concavity of the linear entropy, the average linear entropy before merging is at most $v(\rho)$,
while by optimality it is at least $v(\rho)$.
Hence, by strict concavity, every positive-probability path whose final outcome is $i$
has output state $x_i$.
If some $x_i$ admitted a return that further lowered the average linear entropy,
then the average linear entropy of the whole process would also decrease; hence every $x_i$ is a minimal state.

The positive weights $p_i$ form a stationary distribution of the transition matrix
$P_{ji}=\Tr(K_ix_jK_i^\dagger)$.
Since the ranks of both marginals cannot increase during transitions,
stationarity requires every positive-probability transition to preserve these two ranks.
For each row of the transition matrix, the average decreases of $g_A$ and $g_B$ are both nonnegative,
while their respective stationary averages are zero; hence the decrease in every row is zero.

If two branch states are LU equivalent on their respective rectangular subspaces, we say they belong to the same
type. Positive-probability transitions can occur only within the same type.
For two rectangular subspaces of different types, every $K_i$ vanishes on at least one of them;
by completeness, these two subspaces are mutually orthogonal.
If some rectangular subspace fills the entire system, then every nonzero $K_i$ is proportional to
a product unitary, and hence $\rho$ itself is a minimal state.

Different copies $x_j=V_jxV_j^\dagger$ of the same type may overlap.
For these product isometries $V_j$, $K_iV_j$ is either zero
or proportional to $V_iL_{ij}$, where $L_{ij}$ is a product unitary leaving $x$ invariant.
By completeness, $[V_j^\dagger V_k,x]=0$.
Taking the complex conjugate of the factor on Bob's side yields the corresponding commutation relation for $x^\Gamma$.

If the support space on Alice's side is the entire local space,
then every nonzero overlap operator is proportional to a product unitary leaving $x$ invariant.
Using these unitary operators, the frames of overlapping copies on Alice's side can be chosen to be identical.
Then local irreducibility implies that the overlap operators on Bob's side are all scalar operators.
Diagonalizing the positive operator on the label space then gives copies with mutually orthogonal ranges on Bob's side.
The same argument applies to different embeddings of a minimal state that share a common decoder
(see Sections~\ref{sm:sec:5} and~\ref{sm:sec:13} of~\cite{sm}).

\partitle{Why the spectrum matters}
For $q\ge p$ both marginals generically have full rank.
A nontrivial commuting Bob projection would split a spectral subspace of
dimension between $p$ and $D-p$, a null event even allowing the
projection to vary (Sec.~\ref{sm:sec:4} of Ref.~\cite{sm}).
Orthogonalization thus excludes full Alice support for any
type of a nonminimal input. For $m=2$ this excludes entanglement.
For $m=3$ nonorthogonal Bob ranges of an entangled type force
the same Alice plane. Orthogonalization gives a proper reducing
rectangle carrying entanglement, excluded by dimension counting
(Sec.~\ref{sm:sec:5} of Ref.~\cite{sm}).

For $m\ge4$ vary the eigenbasis at fixed spectrum. Within a type
of weight $w$, distinct eigenspaces of $x$ remain orthogonal across
copies since the overlaps commute with $x$. A level $\mu$ of
multiplicity $d_\mu$ contributes trace $wd_\mu\mu$ on a reducing
subspace. Both this trace and $w$ are sums of input eigenvalues,
leaving finitely many possible $w$ and $\Tr x^2$.

After conjugating Bob's factors, group the eigenvalues $z_i$ of
$\rho^\Gamma$ on this type by levels $\nu_G$ of $x^\Gamma$.
The multiplicities $e_G$ in $x^\Gamma$ can differ from the group
sizes $|G|$. Each group sums to $we_G\nu_G$ and has one strict
sign or consists of zeros. Since $\Tr[(x^\Gamma)^2]=\Tr x^2$, we obtain
\begin{equation}
 \sum_G\sum_{i\in G}z_i=w,\qquad
 \sum_G\frac{1}{e_G}\left(\sum_{i\in G}z_i\right)^2=w^2\Tr x^2 .
 \label{eq:groups}
\end{equation}
On each analytic chart a fixed assignment satisfies
Eq.~(\ref{eq:groups}) identically or on a null set~\cite{zero}.
A countable cover and finitely many assignments and right-hand
sides give a common exceptional set independent of channel and target.

For $q\ge\max(p,2)$ we test these identities by continuing the roots
along loops on the complexified orbit. Call roots that depend on the
eigenbasis varying. We construct lines along which more than half
the roots grow with distinct nonzero slopes. Loops around double
roots permute this subset arbitrarily, possibly moving other roots.
A second orbit of varying roots would miss the growing roots.
Its elementary symmetric functions would be polynomials along
these lines and bounded on a ray, hence constant. The corresponding vector fields
and their Lie brackets force global constancy, a contradiction.
Transitivity and the subset size then give all even permutations
of varying roots (Secs.~\ref{sm:sec:perm} and \ref{sm:sec:11} of Ref.~\cite{sm}).
We continue only the identities and use signs at the physical point.

Each monomial in a squared residual uses at most four of at
least 16 varying positions. Swapping two unused positions pairs
even and odd contributions. The mean square thus vanishes over
all permutations, so each real residual vanishes.

Exchanging varying roots in the linear identity puts them in
one type. The quadratic identity allows one group or separate
groups with equal sums of constant entries. Varying roots
outnumber constant ones, so in the latter case one sum is empty.
Signs then force singletons.

For each constant root $\lambda$ of $\rho^\Gamma$ with eigenspace
$K_\lambda$, differentiation along the unitary orbit gives
$[\rho,(\ket y\bra{y'})^\Gamma]=0$ for $y,y'\in K_\lambda$.
Each nonzero partially transposed dyad has range equal to the Alice
support of $y$ tensored with the conjugate Bob support of $y'$.
Since $n>m$ for constant roots, dimension counting places
these proper reducing rectangles in one level of multiplicity
$D-q>D/2$. For unit $y\in K_\lambda$, $\Tr[\rho(\proj y)^\Gamma]=\lambda$
identifies this level, so the constant root is unique. The ranges
span a rectangle on which $\rho=\lambda I$
(Sec.~\ref{sm:sec:11} of Ref.~\cite{sm}). Set $K=K_\lambda$, or
$K=\{0\}$ if no root is constant.

For singletons, all conjugated copy rectangles of this type contain
the eigenlines spanning $K^\perp$. For $K\ne\{0\}$ this is
$\ran[(\rho-\lambda I)^\Gamma]$. Since $q\ge p$, $\ran(\rho-\lambda I)$
generically has full local supports. Partial transposition preserves
this property, forcing a full rectangle.

For a single group at level $\nu$, each conjugated embedding
of this type maps $\ran(x^\Gamma-\nu I)$ into $K$ by intertwining.
Other types lie there by orthogonality. For an entangled type
local irreducibility gives full local supports for this nonzero range.
This excludes $K=\{0\}$. The original copies of the entangled type thus lie in the rectangle
where $\rho=\lambda I$, so a branch selecting this type gives a product state
or zero (Sec.~\ref{sm:sec:11b} of Ref.~\cite{sm}).

For $q=1$, $q\ge p$ forces $m=n$. In Schmidt bases of the exceptional
eigenvector the generically simple spectrum of $\rho^\Gamma$ makes
the span of the embedded top eigenvectors of an entangled type
invariant under projection onto each off-diagonal product line
(Sec.~\ref{sm:sec:square} of Ref.~\cite{sm}). Each $V_j^\dagger$
maps this span into the entangled top eigenline of $x$. A product
vector therein would pull back to zero under every $V_j^\dagger$,
hence be orthogonal to the span. Only matching Schmidt labels occur.
The label sets coincide or are disjoint, since partial overlap
gives a nonscalar squared modulus. Each rectangle reduces $\rho$
and contains the exceptional vector of full Schmidt rank, forcing a
full rectangle. Thus entangled inputs are generically minimal for $q\ge p$.

\partitle{Completing the classification}
When $q<p$, remove the unoccupied or uniformly occupied levels in Eq.~(\ref{eq:split}).
The remaining state $\tau$ acts on an $m\times mq$ system,
and its eigenvalue $\lambda/t$ has multiplicity $(m^2-1)q$, so $p'=q'=q$.
For almost all $\mathcal B$, the conditional distribution of the compressed eigenframe given $\mathcal B$
is absolutely continuous with respect to the Haar frame measure
(see Section~\ref{sm:sec:14} of~\cite{sm}).
Therefore, $\tau$ is a minimal state.

When $t=1$, the properties of the overlap operator directly yield Eq.~(\ref{eq:target}).
When $t<1$, after $RF$, measure which block the system lies in.
The probability weight flowing out of the first block is exactly equal to the probability weight flowing in from the second block.
If this weight is nonzero, replacing the outgoing part by the normalized incoming separable state
yields a return for $\tau$. After refining its Kraus representation,
at least one positive-probability branch gives a pure product state, contradicting the minimality of $\tau$.
Therefore, $RF$ restores the two blocks separately.

Fix a SEP return channel $R$, and denote its adjoint by $R^*$.
Let $P_2$ be the projection onto the second block.
By the properties of zero-probability branches, $M=R^*(P_2)$ vanishes on the rectangular subspace of every copy,
while it equals the identity operator on $\supp F(\eta)$.
Since every copy fills Alice's entire local space,
$F(\eta)$ can occupy only the remaining levels on Bob's side.
Thus, from $M\sigma=(1-t)\zeta$,
$\zeta=F(\eta)$ is uniquely determined by the target state and is independent of the choice of encoder.

When $t<1$, each copy yields an eigenvalue $w_j\lambda$
with multiplicity at least $(m^2-1)q>q$.
Among all eigenvalues of $\rho$, only $\lambda$ has such a high multiplicity.
Therefore, if the two states are isospectral, there can be only one copy, and the remaining part must be the maximally mixed state.
When $t=1$, requiring only that the two states have the same rank is enough to guarantee that there is only one copy.

When $r<p$, the purification of the initial state can be recovered via any reversible target state.
When $r\ge p$, Eq.~(\ref{eq:local}) gives $\QQ=\OO_{\LU}$,
and $\RR$ strictly contains $\QQ$ if and only if $s<p$, i.e., $ms<n$.\proofend
\partitle{Discussion}
Fix a spectrum satisfying $ms<n$. For almost all entangled input states with this spectrum, once a reversible target state is chosen, the entropy deficit of the separable block is also determined. Any SEP encoder that converts the initial state into this target state loses at least
$2(1-t)[\log_2(m(n-b))-S(\zeta)]$ bits of mutual information
(see Corollary~S1 of~\cite{sm}).
As long as the target state lies outside the LU orbit, this lower bound is strictly positive, and hence even joint decoding cannot recover the purification of the initial state.

Bob can restore the probability distribution of the labels, but he cannot restore the correlations between the labels and $Z$.
In the example of Eq.~(\ref{eq:localitygap}), the joint encoder retains the labels and therefore loses $\log_2 c-2+o(1)$ fewer bits of mutual information than optimal LOCC.

Even when the spectrum is nondegenerate, exceptional eigenbases may still exist
(see Section~\ref{sm:sec:exception} of~\cite{sm}).
For an arbitrary given mixed state, which degrees of freedom can Alice and Bob discard during a reversible LOCC conversion and then re-prepare by local operations?


\onecolumngrid
\clearpage
\par
\setcounter{page}{1}
\setcounter{section}{0}
\setcounter{subsection}{0}
\setcounter{equation}{0}
\setcounter{NAT@ctr}{0}
\renewcommand{\theHequation}{SM.\arabic{equation}}

\setcounter{secnumdepth}{2}
\renewcommand{\thesection}{S\arabic{section}}
\renewcommand{\thesubsection}{\thesection.\arabic{subsection}}
\renewcommand{\theequation}{S\arabic{equation}}
\renewcommand{\thepage}{S\arabic{page}}

\makeatletter
\frontmatter@init
\let\author\SMauthor
\let\affiliation\SMaffiliation
\let\maketitle\frontmatter@maketitle
\def\title@column#1{\minipagefootnote@init#1\minipagefootnote@foot}
\let\close@column\newpage
\@booleanfalse\twocolumn@sw
\@booleanfalse\titlepage@sw
\def\NAT@bibsetnum#1{\setlength{\topsep}{\z@}\NATx@bibsetnum{\ref{sm:LastBibItem}}}
\makeatother
\let\OriginalLabel\label
\newcommand{\SMfrontlabel}[1]{\OriginalLabel{sm:#1}}
\let\label\SMfrontlabel
\title{Supplemental Material for\texorpdfstring{\\}{}
Exact Reversibility of Bipartite Mixed-State Entanglement\texorpdfstring{\\}{}
in Arbitrary Dimensions: Generic Classification and Sharp Thresholds}
\author{Wei Song}
\email{wsong1@mail.ustc.edu.cn}
\affiliation{School of Physics and Materials Engineering, Hefei Normal University, Hefei 230601, China}
\author{Xiao-Lan Zong}\email{zxl@hfnu.edu.cn}
\affiliation{School of Physics and Materials Engineering, Hefei Normal University,
Hefei 230601, China}
\maketitle
\let\label\OriginalLabel
\newcommand{\smclaim}[1]{\par\smallskip\noindent\textbf{#1.}\enspace}

\noindent
Let $\rho$ be a quantum state on $\CC^m\otimes\CC^n$, where $2\le m\le n$,
and let $Z$ be the reference system purifying $\rho$.
For a class $\mathcal C$ of deterministic channels acting on $AB$, define
\[
\begin{aligned}
 \RR_{\mathcal C}(\rho)&=\{\sigma:\exists\,F,R\in\mathcal C,\quad
 F(\rho)=\sigma,\ R(\sigma)=\rho\},\\
 \QQ_{\mathcal C}(\rho)&=\{\sigma:\exists\,F,R\in\mathcal C,\quad
 F(\rho)=\sigma,\ R(\sigma)=\rho,\ F_e(\rho,RF)=1\}.
\end{aligned}
\]
Here $F_e$ is the entanglement fidelity defined in Eq.~\eqref{sm:eq:fe}.
For local operations and classical communication (LOCC), the subscript is omitted.
Let $\SEP$ denote separable channels,
and let $\OO_{\LU}(\rho)$ denote the local unitary orbit of $\rho$.
Throughout this paper, only a single copy of the input state is considered, and no catalyst is used.
The decoder receives only $AB$, and neither Alice nor Bob can access $Z$.

Let $D=mn$ and $\rho=U\Lambda U^\dagger$, where
$\Lambda=\diag(\lambda_1,\ldots,\lambda_D)$.
Let $r=\operatorname{rank}\rho$,
$s=\min_{\lambda>0}\operatorname{rank}(\rho-\lambda I)$,
$p=\lceil n/m\rceil$, and $q=\min(r,s)=D-h$,
where $h$ is the largest multiplicity among all eigenvalues, including zero.
Then $ms<n$ is equivalent to $q<p\le r$.
Indeed, if $s<p$, then $r\ge D-s\ge D-p+1\ge p$.
Conversely, if $q<p\le r$, then necessarily $s=q$.
In the following, fix $\Lambda$ and choose $U$ randomly according to the Haar measure.
The fixed-rank case is deferred to Section~\ref{sm:sec:15}.
Let $\Gamma$ denote partial transposition on Bob's side,
and let an overline denote elementwise complex conjugation in the chosen basis.
Local isometries all act on the corresponding support subspaces.

\par\smallskip
{\small\noindent\begin{tabular*}{\linewidth}{@{}l@{\extracolsep{\fill}}ll@{}}
\hline
Letter & Result & Proof or construction here\\ \hline
\eqref{eq:return}--\eqref{eq:pur} & Returns and purification recovery & \ref{sm:sec:refdefs}, Eq.~\eqref{sm:eq:fe}\\
\eqref{eq:ranks}--\eqref{eq:criteria} & Thresholds at fixed spectrum and rank & Theorem~S1, \ref{sm:sec:15} and \ref{sm:sec:both}, Eq.~\eqref{sm:eq:qsets}\\
\eqref{eq:local} & Local ranks for arbitrary inputs & \ref{sm:sec:allref}, Eq.~\eqref{sm:eq:anyref}\\
\eqref{eq:split}--\eqref{eq:target} & Sector decomposition and reversible targets & \ref{sm:sec:decode}, especially \ref{sm:sec:14}, Eqs.~\eqref{sm:eq:7} and \eqref{sm:eq:8}\\

\eqref{eq:example} & The $2\times6$ pair, $(u,v)=(3/5,4/5)$ & \ref{sm:sec:family}, Eq.~\eqref{sm:eq:family} with $k=1$, $c=2$\\
\eqref{eq:singlet} & Singlet and sector constraints & \ref{sm:sec:family}, Eqs.~\eqref{sm:eq:forced}--\eqref{sm:eq:pairdet}\\
\eqref{eq:bit}, \eqref{eq:nine} & Loss and fidelity at $c=2$ & Eqs.~\eqref{sm:eq:compression}, \eqref{sm:eq:info} and \eqref{sm:eq:sharp}\\
\eqref{eq:localitygap}--\eqref{eq:coherent} & Local and joint losses, Bob's protocol & \ref{sm:sec:mutual}--\ref{sm:sec:global}, Eqs.~\eqref{sm:eq:optimal}--\eqref{sm:eq:jointbound} with $k=1$\\
\eqref{eq:stability} & Stability at finite error & \ref{sm:sec:approx}, Eq.~\eqref{sm:eq:stability} and proof of Corollary~S1\\
\eqref{eq:det} & Marginal determinant bound & \ref{sm:sec:1}, Eq.~\eqref{sm:eq:localdet}\\
\eqref{eq:cross} & Local overlaps on the support & \ref{sm:sec:allref}, Eq.~\eqref{sm:eq:twooverlap}\\
\eqref{eq:cost}--\eqref{eq:groups} & Minimizing returns and spectral tests & Lemma~S5, Eqs.~\eqref{sm:eq:variance}, \eqref{sm:eq:3}, \eqref{sm:eq:parity} and \eqref{sm:eq:swap}\\

Beyond \eqref{eq:local} & Joint decoding after SEP encoding & \ref{sm:sec:bound}, Eq.~\eqref{sm:eq:loss}\\
Discussion & Loss for a fixed reversible target & \ref{sm:sec:noflow} and \ref{sm:sec:sharp}, Corollary~S1\\
Discussion & Exceptional eigenbases & \ref{sm:sec:exception}, Eqs.~\eqref{eq:example} and \eqref{sm:eq:special}\\ \hline
\end{tabular*}\par}

\section{Separable operations that return the input}\label{sm:sec:returns}
\subsection{A determinant bound on the marginal supports}\label{sm:sec:1}
We call the tensor product of two subspaces a rectangular subspace, or simply a rectangle.
Thus, $\mathcal S(x)=\supp x_A\otimes\supp x_B$
is the smallest rectangle containing $\supp x$.
Decomposing the Choi operator of a separable channel into a finite sum of positive rank-one product operators
yields a set of product Kraus operators
$K_i=A_i\otimes B_i$ satisfying $\sum_i K_i^\dagger K_i=I$.
Let $p_i=\Tr(K_i xK_i^\dagger)$; when $p_i>0$,
write $p_i x_i=K_i xK_i^\dagger$.
We omit zero-probability branches from averages.

On any product branch, the ranks of the two marginal states cannot increase,
because the rectangle of the output state is contained in
$A_i(\supp x_A)\otimes B_i(\supp x_B)$.

\smclaim{Lemma S1 (Marginal determinants)}
Assume that every positive-probability branch keeps the ranks of both marginal states unchanged.
Then the two averages in Eq.~\eqref{sm:eq:localmean} cannot increase.
If both inequalities are equalities simultaneously, then every positive-probability branch
on $\mathcal S(x)$ is proportional to a product isometry, while every zero-probability branch vanishes on this subspace.

\tc{Proof.}
Let $a=\operatorname{rank}x_A$ and $g_A(x)=(\det_+ x_A)^{1/a}$,
where $\det_+$ denotes the product of all strictly positive eigenvalues.
Take a purification of $x$ and write its Schmidt decomposition with respect to $A|BZ$ as
$\sum_\alpha\sqrt{\lambda_\alpha}\,
|\alpha\rangle|r_\alpha\rangle$.
Let $\mathcal A=\supp x_A$ and
$\mathcal D=\operatorname{span}\{|r_\alpha\rangle\}_\alpha$.
As in Eq.~\eqref{eq:det} of the main text, compress the corresponding positive operators
onto these two Schmidt supports, obtaining
\[
 E_i=P_{\mathcal A}A_i^\dagger A_i|_{\mathcal A},\qquad
 G_i=P_{\mathcal D}(B_i^\dagger B_i\otimes I_Z)|_{\mathcal D}.
\]
By completeness of the Kraus operators,
$\sum_i E_i\otimes G_i=I_a\otimes I_a$.
In the two corresponding Schmidt bases,
$(G_i^T)_{\alpha\beta}=\langle r_\beta|
(B_i^\dagger B_i\otimes I_Z)|r_\alpha\rangle$.
When $p_i>0$, the unnormalized marginal state on Alice's side is
\[
 \begin{aligned}
 p_i(x_i)_A
 &=A_i\Tr_B[(I\otimes B_i^\dagger B_i)x]A_i^\dagger\\
 &=A_i x_A^{1/2}G_i^T x_A^{1/2} A_i^\dagger .
 \end{aligned}
\]
Since the rank of this marginal state remains $a$, $A_i|_{\mathcal A}$ must be injective.
Using its polar decomposition and $\det G_i^T=\det G_i$, we obtain
\begin{equation}
 p_i g_A(x_i)=g_A(x)(\det E_i\det G_i)^{1/a}
 \le g_A(x)\frac{\Tr E_i\Tr G_i}{a^2}.
 \label{sm:eq:localdet}
\end{equation}
Taking the trace of the completeness relation shows that the right-hand side of the above inequality sums to exactly $g_A(x)$ over all branches.
Carrying out the same derivation on Bob's side gives
\begin{equation}
 \sum_i p_i g_A(x_i)\le g_A(x),\qquad
 \sum_i p_i g_B(x_i)\le g_B(x).
 \label{sm:eq:localmean}
\end{equation}
When $a\ge2$, if the purification is restricted to the Schmidt supports on both sides of the partition $A|BZ$, its $G$-concurrence is exactly
$a g_A$~\cite{sm:Gour,sm:GGour}.

If both inequalities above are equalities simultaneously, then for every positive-probability branch,
the AM--GM inequalities on both sides must be equalities.
At this point, $A_i^\dagger A_i$ and $B_i^\dagger B_i$, compressed onto their respective input support spaces, are scalar operators,
and hence $K_i|_{\mathcal S(x)}=\sqrt{p_i}V_i$,
where $V_i$ is a product isometry.
Summing only over these positive-probability branches, the sum of the corresponding effect operators already equals the identity operator on
$\mathcal S(x)$.
Therefore, even if $x$ is not full-rank on $\mathcal S(x)$,
every zero-probability branch must vanish on the entire $\mathcal S(x)$.\proofend

Suppose two successive SEP channels return $x$ on every positive-probability path.
Each positive-probability intermediate branch has such a continuation,
so neither marginal rank can drop at either step.
Since the final averages of $g_A$ and $g_B$ equal their initial values,
both inequalities in Eq.~\eqref{sm:eq:localmean} are saturated at the first step
and for each intermediate state at the second.

\subsection{A return with minimum average linear entropy}\label{sm:sec:2}
If a complete set of product Kraus operators satisfies $\sum_i p_i x_i=x$,
we call this set a \emph{return} for $x$.
Let the linear entropy and its minimum average over all returns be denoted by
\[
       f(x)=1-\Tr x^2,\qquad v(x)=\min_{\rm returns}\sum_i p_i f(x_i).
\]
This minimum is attained. Let the dimension of the composite system be $d$,
and write each nonzero Kraus operator as $K_i=\sqrt{\omega_i}L_i$,
where $\omega_i=\Tr K_i^\dagger K_i/d$ and the weights sum to $1$.
All product matrices $L$ satisfying $\Tr L^\dagger L=d$ form a compact set.
Consider the map
\[
 L\longmapsto
   (L^\dagger L,\ LxL^\dagger,\ \pi f(LxL^\dagger/\pi)),
       \qquad\pi=\Tr LxL^\dagger .
\]
When $\pi=0$, define the third component to be zero so that the map remains continuous.
The convex hull of these triples is also compact. Fixing the first two components to be $I,x$
in this convex hull and then minimizing the third component gives the minimum.
By Carath\'eodory's theorem, the number of terms required is at most $2d^2+2$,
and this upper bound is independent of $x$.

For every integer $j\ge1$, the states satisfying $v(x)\le f(x)-1/j$ form a closed set.
Indeed, all quantum states, weights, and normalized product matrices satisfying the above two constraints
and the corresponding upper bound on the third component together form a compact set,
and the set of states in question is exactly the projection of this compact set onto the state space.
Taking the union over all $j$ gives the Borel set $\{x:v(x)<f(x)\}$.

Restricting the whole system to $\mathcal S(x)$ does not change this minimum.
By positive semidefiniteness, the output state of every positive-probability branch of any return
is supported on $\supp x$.
Restrict the input to $\mathcal S(x)$, and then have the two parties project the output onto
the support spaces of their respective marginal states, and reset any state lying in the orthogonal complement
to some fixed state in that support space. This does not change the original branch probabilities or output states.
Conversely, for a return defined on $\mathcal S(x)$,
applying the same local projections and resets before the channel acts
extends it to the whole system.

If $v(x)=f(x)$, we call $x$ a minimal state.
This is equivalent to every positive-probability branch of every return yielding $x$, because
\begin{equation}
 f(x)-\sum_i p_i f(x_i)=\sum_i p_i\|x_i-x\|_2^2,
 \label{sm:eq:variance}
\end{equation}
where $\|\cdot\|_2$ is the Hilbert--Schmidt norm.
On the marginal support spaces of a minimal state $x$,
every operator of the form $A\otimes I$ or $I\otimes B$ that commutes with $x$
must be a scalar operator. Otherwise, at least one of its real or imaginary parts has a nontrivial spectral projection,
and measuring this projection decomposes $x$ into two different states.
We call this property local irreducibility.

Let $x$ be a minimal state whose two marginals are both full-rank.
Take any pair of SEP channels that convert $x$ into a target state and then back into $x$,
and refine each into its product Kraus branches.
Since every positive-probability path returns to $x$, by Section~\ref{sm:sec:1},
every nonzero Kraus operator in the two steps is proportional to a product unitary.
For any positive-probability intermediate state, every nonzero reverse Kraus operator
also has positive probability of acting, since otherwise it would vanish on the entire rectangle.
Fixing any one such nonzero reverse Kraus operator
shows that all positive-probability forward branches yield the same output state.
Therefore, the target state is LU equivalent to $x$.

\smclaim{Lemma S2 (Structure of a minimizing return)}
In a return that attains the minimum, every state obtained with positive probability
is a minimal state on its own rectangle.
If the same return is applied again, every positive-probability transition
on the corresponding input rectangle is proportional to a product isometry.
If two branch states are not LU equivalent on their respective rectangles,
then these two rectangles are mutually orthogonal.

\tc{Proof.}
For an arbitrary input state $\rho$, choose a return that attains the minimum
and apply it twice consecutively. For a positive-probability branch, write
$p_j x_j=K_j\rho K_j^\dagger$.
Merging the branches according to the second measurement outcome $i$ gives
\[
 \sum_j p_j K_i x_j K_i^\dagger=K_i\rho K_i^\dagger=p_i x_i .
\]
By concavity of the linear entropy, the average linear entropy before merging is at most
$\sum_i p_i f(x_i)=v(\rho)$.
On the other hand, the two steps together are themselves a return for $\rho$,
so the average linear entropy is exactly $v(\rho)$.
By Eq.~\eqref{sm:eq:variance},
every positive-probability path whose final outcome is $i$ has output state $x_i$.
Each $x_j$ is minimal. Otherwise, on outcome $j$ we could append a better
return on its rectangle, extended by the local resets above, and lower the average.

For all indices of positive-probability branches, define
$P_{ji}=\Tr K_i x_j K_i^\dagger$.
If $p_i=0$, then for every $x_j$ the probability of outcome $i$ is also zero.
Thus $P$ is a stochastic matrix, and $\sum_j p_j P_{ji}=p_i$.
Since the ranks of both marginal states cannot increase during transitions,
while their averages under the stationary distribution remain unchanged,
every positive-probability transition must preserve these two ranks.
Hence Eq.~\eqref{sm:eq:localmean} can be applied to every row of $P$.
Again by stationarity, the weighted averages of the differences between the two sides of the two inequalities are both zero.
Since the differences in every row have the same sign, both inequalities must be equalities in every row.
Therefore, every positive-probability transition is proportional to a product isometry
on the entire input rectangle, while every zero-probability transition vanishes on that rectangle.

If two branch states are LU equivalent on their respective rectangles,
we say they belong to the same \emph{type}.
Thus a positive-probability transition $x_j\to x_i$ can occur only within the same type.
For two rectangles of different types,
every Kraus operator in the second step vanishes on at least one of them.
Taking arbitrary vectors $u,v$ from these two rectangles, respectively, completeness gives
$\langle u,v\rangle=\sum_i\langle K_i u,K_i v\rangle=0$.\proofend

A separable minimal state must be a pure product state,
because preparing it according to its pure product-state decomposition makes the average linear entropy zero.
If some rectangle fills the whole system, then all output states belong to the same type.
Applying the original return again to that branch shows that every nonzero Kraus operator
is proportional to a product unitary on the whole system.
Therefore $v(\rho)=f(\rho)$.

In particular, every two-qubit entangled state is a minimal state.
This is because in the ensemble of branch states attaining the minimum, at least one state is entangled,
and both marginals of that state have rank $2$.

For a given type, take a state $x$ on an $a\times b$ system as representative,
and call each embedded state $x_j=V_jxV_j^\dagger$ a copy of $x$.
Write the corresponding product isometries as $V_j=C_j\otimes D_j$.
For indices belonging to this type, completeness and the above transition rule give
\begin{equation}
 K_i V_j=\alpha_{ij}V_i L_{ij},\qquad
 V_j^\dagger V_k=\sum_i\bar\alpha_{ij}\alpha_{ik}L_{ij}^\dagger L_{ik}.
 \label{sm:eq:1}
\end{equation}
Here $L_{ij}$ is a product unitary leaving $x$ invariant.
When $\alpha_{ij}=0$, one may take $L_{ij}=I$.
In the sum only indices $i$ belonging to this type contribute,
and hence $[V_j^\dagger V_k,x]=0$.

Let $V_j^\#=C_j\otimes\bar D_j$.
Taking the partial transpose of the Kraus completeness relation shows that
completeness still holds after taking the complex conjugate of all Bob-side factors.
The relations among the product operators change by at most a phase,
while the conjugated stabilizers leave $x^\Gamma$ invariant.
Therefore, even if $x^\Gamma$ is not positive semidefinite, we still have
$[(V_j^\#)^\dagger V_k^\#,x^\Gamma]=0$.

\subsection{Overlaps and the two spectral identities}\label{sm:sec:3}
Let $A=C_j^\dagger C_k$ and $B=D_j^\dagger D_k$;
then $V_j^\dagger V_k=A\otimes B$.
Let $P=A^\dagger A$ and $Q=B^\dagger B$.
On Alice's side, choose a basis in which $P=\diag(\xi_u)$,
and denote by $x_{uv}$ the blocks of $x$ acting on Bob's side in this basis.
From the two commutation relations above we obtain
\begin{equation}
 \xi_u Qx_{uv}=\xi_v x_{uv}Q,\qquad
 \xi_u x_{uv}Q=\xi_v Qx_{uv}.
 \label{sm:eq:2}
\end{equation}
Indeed, $A\otimes B$ and its adjoint both commute with $x$,
so $P\otimes Q$ also commutes with $x$.
Similarly, $P\otimes\bar Q$ commutes with $x^\Gamma$.
Transposing back the blocks on Bob's side gives the second equation.
When $\xi_u\ne\xi_v$, necessarily $Qx_{uv}=x_{uv}Q=0$.
If $Q$ is invertible, then local irreducibility implies that $P$ is a scalar operator.
In this case, if the overlap operator is nonzero, $Q$ must also be a scalar operator.
Interchanging the roles of Alice and Bob, the same argument holds.

\smclaim{Lemma S3 (Spectral constraints)}
For each type, the three equalities in Eq.~\eqref{sm:eq:3} all hold.
Once the spectrum of the initial state is fixed, the right-hand sides of the last two equalities can each take only finitely many values,
and these possible values are independent of the choice of minimizing return.

\tc{Proof.}
Let the total probability of the type under consideration be $w=\sum_j p_j$.
All sums below run over all branches of this type. Let
\[
 H=\sum_j p_j V_jV_j^\dagger,\qquad
 H^\Gamma=\sum_j p_j V_j^\#(V_j^\#)^\dagger,\qquad
 W=\ran H,\quad W'=\ran H^\Gamma=\sum_j\ran V_j^\#,\quad T=\rho^\Gamma .
\]
From Eq.~\eqref{sm:eq:1} and the corresponding relation obtained by taking the complex conjugate on Bob's side,
we obtain $\rho V_j=H V_j x$ and $T V_j^\#=H^\Gamma V_j^\# x^\Gamma$.
The rectangles of different types are mutually orthogonal on at least one side,
and hence remain orthogonal after taking the complex conjugate on Bob's side.
Multiplying the above two equations on the right by $p_jV_j^\dagger$ and
$p_j(V_j^\#)^\dagger$, respectively, and summing over $j$ gives
$[\rho,H]=[T,H^\Gamma]=0$.
Therefore, $S=H^+\rho|_W$ and $S'=(H^\Gamma)^+T|_{W'}$
are both Hermitian operators, and satisfy respectively the intertwining relations
$SV_j=V_jx$ and $S'V_j^\#=V_j^\#x^\Gamma$.
The superscript $+$ denotes inversion on the range and zero extension on its orthogonal complement.

Since the embedded eigenbases span $W$ and $W'$, respectively,
$S$ and $S'$ have no other eigenvalues on the corresponding spaces.

Let $\mu$ be an eigenvalue of $x$ with multiplicity $d_\mu$.
Let $\Pi_\mu$ and $Q_\mu$ be the spectral projections of $x$ and $S$ corresponding to $\mu$, respectively.
Then $Q_\mu V_j=V_j\Pi_\mu$. Hence
\[
 \Tr Q_\mu H=\sum_j p_j\Tr(V_j^\dagger Q_\mu V_j)=w d_\mu,\qquad
 \Tr Q_\mu\rho=w d_\mu\mu .
\]
Let $P_W$ be the orthogonal projection onto $W$.
Both $w=\Tr(P_W\rho)$ and $\Tr(Q_\mu\rho)$
are obtained by summing some eigenvalues from the spectrum of the initial state.
Therefore, regardless of how the Kraus representation is chosen,
$\mu$ belongs to the following finite set:
\[
  \left\{\frac{\sum_{i\in I}\lambda_i}
  {d\sum_{j\in J}\lambda_j}\ \middle|\ I\subseteq J\subseteq\{1,\ldots,D\},
  \ \sum_{j\in J}\lambda_j>0,\ 1\le d\le D,\ d\in\mathbb N\right\}.
\]
It follows that $\Tr x^2$ can also take only finitely many values.

Similarly, on $W'$, choose a common eigenbasis of $T$ and $S'$,
and group the eigenvalues $z_i$ of $T$ according to the distinct eigenvalues $\nu_G$ of $S'$.
Here $e_G$ denotes the multiplicity of $\nu_G$ in $x^\Gamma$,
while the number $|G|$ of eigenvalues in the group is the multiplicity of $\nu_G$ in $S'$.
For the type under consideration, we have
\begin{equation}
 \sum_{i\in G}z_i=w e_G\nu_G,\qquad
 \sum_{i\ {\rm in\ type}}z_i=w,\qquad
 \sum_G\frac{(\sum_{i\in G}z_i)^2}{e_G}=w^2\Tr x^2 .
 \label{sm:eq:3}
\end{equation}
The last equality uses $\Tr[(x^\Gamma)^2]=\Tr x^2$.
Since $H^\Gamma$ is positive definite on $W'$,
the eigenvalues within each group are either all positive, all negative, or all zero.
Directions not occupied by any type correspond only to zero eigenvalues.\proofend

\section{Geometry of a prescribed spectral orbit}\label{sm:sec:geometry}
\subsection{Local projections and reducing product subspaces}\label{sm:sec:4}
If the orthogonal projection onto a subspace commutes with a Hermitian operator,
we call that subspace a reducing subspace of the operator.

\smclaim{Lemma S4 (Generic reducing subspaces)}
Assume $q\ge p$. For almost all eigenbases, both marginals are full-rank,
and every operator on Bob's side that commutes with $\rho$ can only be a scalar operator.
If $m\ge3$, then the restriction of $\rho$ to any proper reducing rectangle
is also necessarily a scalar operator.

\tc{Proof.}
First fix the projection and compute the dimension of the space of spectral subspaces compatible with it,
and then include the degrees of freedom of the projection itself.
Since $r\ge p$, when a set of Gaussian random vectors is used to generate $\ran\rho$,
their local components on the two sides almost surely span the entire local spaces, respectively.
The same argument applies to the direct sum of any eigenspaces whose dimension is at least $p$.
We can always choose such a direct sum whose dimension $u$ lies in $[p,D-p]$.
Indeed, the multiplicity of every eigenvalue is at most $D-p$.
If all multiplicities are less than $p$, add the eigenspaces one by one
until the total dimension first reaches or exceeds $p$.
At this point the total dimension is at most $2p-2\le D-p$.

Suppose there exists a nontrivial projection $I\otimes P$ commuting with $\rho$.
Then the chosen spectral subspace is split into two parts,
lying respectively in two blocks on Bob's side of dimensions $b_1,b_2$,
with $b_1+b_2=n$. Denote the dimensions of these two parts by $u_i$, and let $t_i=u_i/b_i$.
Since the $u_i$ vectors span at most $mu_i$ linearly independent directions on Bob's side,
and the same estimate can be made for the $mb_i-u_i$ basis vectors in the orthogonal complement,
we have $1/m\le t_i\le m-1/m$.

In the following, dimensions are counted as half of the real dimension.
The dimension of the Grassmannian of all $u$-dimensional subspaces is $u(D-u)$.
Choosing the first block on Bob's side requires $b_1b_2$ parameters,
and the second block is then determined.
Subtracting also the dimensions of the corresponding Grassmannians within the two blocks gives the dimension difference
\[
  u(D-u)-b_1 b_2-\sum_i u_i(mb_i-u_i)
     =b_1 b_2[m(t_1+t_2)-2t_1t_2-1]>0 .
\]
The expression in brackets is affine in each variable separately,
so its minimum is attained at a vertex of the rectangular region and equals $1-2/m^2>0$.
The images of these lower-dimensional parameter spaces under smooth maps are sets of measure zero,
and there are only finitely many choices of dimensions.
Therefore, for almost all eigenbases, there is no nontrivial projection on Bob's side commuting with $\rho$.
Applying this conclusion to the spectral projections of the real and imaginary parts of an arbitrary Bob-side operator
shows that any Bob-side operator commuting with $\rho$ must be a scalar operator.

Now consider proper reducing rectangles when $m\ge3$.
If such a rectangle has dimension $m\times b$ with $b<n$,
then the corresponding projection is exactly a nontrivial Bob-side projection already ruled out above.
Thus we only need to consider the case $a\times b$ with $a<m$.
If the restriction of $\rho$ to this rectangle is not a scalar operator,
then this rectangle has nonzero intersection with at least two distinct eigenspaces of $\rho$.
The one with the smaller dimension satisfies $u\le D/2$,
and contains a ray of Schmidt rank at most $c=\min(a,b)$.
The algebraic variety of matrices of rank at most $j$ has complex dimension
$j(m+n-j)$~\cite{sm:CMW}.
First choose such a ray, and then choose a $u$-dimensional subspace containing it.
By dimension counting, for almost all eigenbases we must have
$u\ge(m-c)(n-c)+1$.
If $c=1$, this requires $u\ge(m-1)(n-1)+1>D/2$, a contradiction.
Hence $c\ge2$.

Let $d=\max(a,b)$, $t=cd$, and $v=\min(t,D-t)$.
The chosen $u$-dimensional eigenspace is Haar distributed.
Fix a rectangle and require this eigenspace to decompose along this rectangle
and its orthogonal complement, with intersection dimension $e$ with the rectangle.
The resulting reduction in degrees of freedom is
\[
 e(D-u-t+e)+(u-e)(t-e)\ge uv-(2u+2v-D)_+^2/8\ge uv/2 .
\]
Here $x_+=\max\{x,0\}$.
To obtain the first inequality, replace the rectangle by its orthogonal complement if necessary,
replace $e$ by $u-e$, and then complete the square.
The second inequality follows from $u,v\le D/2$, in which case
$(2u+2v-D)_+\le2\min(u,v)\le2\sqrt{uv}$.
Only when $u=v=D/2$ can the dimension difference attain the lower bound $uv/2$.

After allowing the rectangle to vary, the added degrees of freedom are
$a(m-a)+b(n-b)\le g=c(m-c)+d(n-d)$,
where we used $m\le n$.
Let $i=m-c$ and $j=n-c$. If $v=t$, then
\[
 (ij+1)cd/2\ge(i+j)cd/2\ge ic+jd\ge g .
\]
If the dimension difference is exactly zero after including the degrees of freedom of the rectangle,
one must also have $u=v=D/2$.
Since $i,j>0$, equality in $(i+j)cd/2\ge ic+jd$
requires $c=d=2$.
This gives $D=2cd=8$, contradicting $n\ge m\ge3$.

If $v\ne t$, then $v=i\,n+c(n-d)$.
Using $c(j+1)/2\ge n-1$, we obtain
\[
 uv/2\ge i\,n+(n-1)(n-d)>g .
\]
Here we used
$c(j+1)-2(n-1)=(c-2)(n-c-1)\ge0$.
Therefore, even after including all degrees of freedom of the rectangle,
the dimension of the corresponding smooth incidence spaces is still strictly smaller than that of the original Grassmannian.
Moreover, there are only finitely many choices for the dimensions of the rectangle and for the eigenvalues.

Finally, taking $c=1$, the preceding dimension count for rays also shows that
the initial state has at most one eigenspace containing product vectors.\proofend

\subsection{Full Alice support and the cases \texorpdfstring{$m=2,3$}{m = 2, 3}}\label{sm:sec:5}
Below we consider only cases outside the exceptional set of Lemma~S4.
Assume $q\ge p$, $\rho$ is entangled, and $v(\rho)<f(\rho)$.
Suppose there exists a type whose support space on Alice's side fills the entire local space.
Then the Alice-side factor of every nonzero overlap operator is a unitary operator.
By Eq.~\eqref{sm:eq:2}, the factor on the other side is also proportional to a unitary operator.
By Eq.~\eqref{sm:eq:1}, the normalized overlap operator leaves $x$ invariant.

Connect copies $j$ and $k$ whenever $V_j^\dagger V_k\ne0$.
In each connected component, choose a spanning tree.
Starting from the root, successively multiply the frame of each child node on the right by a stabilizer
so that the overlap operator between parent and child becomes a positive multiple of the identity operator.
After suitably adjusting the phases on the two sides, the frames on Alice's side can be made identical.
Thus all overlap operators within the same connected component have the form
$I\otimes D_j^\dagger D_k$.
By Eq.~\eqref{sm:eq:1} and local irreducibility,
the overlap operators on Bob's side are all scalar operators.

Take an arbitrary unit vector $v_0$ and let $b_j=D_jv_0$.
Since $D_j^\dagger D_k$ is a scalar operator,
we have $D_j^\dagger D_k=\langle b_j,b_k\rangle I$.
Therefore, the map $b_j\otimes v\mapsto D_jv$ preserves inner products
and can be linearly extended to an isometry on the subspace spanned by these vectors.
Diagonalizing the positive operator $\sum_j p_j |b_j\rangle\langle b_j|$ on the label space
allows the original mixed state to be rewritten as a mixture of several copies
whose image spaces on Bob's side are mutually orthogonal,
while keeping the quantum state itself and the subspace spanned by the rectangles unchanged.
The image spaces on Bob's side of different connected components were already mutually orthogonal,
and the orthogonality relations with other types also remain unchanged.
Therefore, each newly obtained rectangle is a reducing subspace of $\rho$.
Unless this rectangle fills the entire system, this contradicts local irreducibility on Bob's side;
the case where it fills the entire system was already ruled out in Section~\ref{sm:sec:2}.
Thus the support space on Alice's side of every type has dimension less than $m$.
When $m=2$, this contradicts the existence of at least one entangled type.

When $m=3$, the support space on Alice's side of an entangled type must be two-dimensional.
Take any two copies whose overlap on Bob's side is nonzero.
Since any two two-dimensional subspaces of $\CC^3$ have intersection of dimension at least one,
the operator norm of $A$ is $1$, and the dimension of its kernel is at most $1$.
Apply on Alice's side in Eq.~\eqref{sm:eq:1} a linear functional that maps $A$ to $1$.
Since the Bob-side factors of the stabilizers all commute with $x_B$,
it follows that $B$ also commutes with $x_B$, and hence $Q$ commutes with $x_B$.
In Eq.~\eqref{sm:eq:2}, if $\xi_u\ne\xi_v$,
then both products are zero. If $\xi_u=\xi_v>0$, then $Q$ commutes with $x_{uv}$.
Thus at most one diagonal block remains to be considered.
Subtracting the other diagonal blocks from $x_B$ shows that this block also commutes with $Q$.
Therefore, by local irreducibility, $Q$ is a positive multiple of the identity operator,
and then Eq.~\eqref{sm:eq:2} gives $P=I$.
Hence the image spaces on Alice's side of all copies in the same connected component coincide completely.
The image spaces on Bob's side of different connected components are mutually orthogonal;
otherwise they would belong to the same connected component.
Following the preceding spanning-tree argument, one obtains several proper reducing rectangles
on which the restriction of $\rho$ is not a scalar operator,
contradicting the conclusion of Section~\ref{sm:sec:4}.

\section{Permutations of partial-transpose eigenvalues}\label{sm:sec:perm}
\subsection{The permutation lemma and linear families on the orbit}\label{sm:sec:6}
For the case $m\ge4$ and $q\ge\max(p,2)$,
we examine how the eigenvalues of $T(g)=(g\Lambda g^{-1})^\Gamma$ vary
under analytic continuation along closed paths in the complex matrix group $\GL_D(\CC)$.
Let the number of blocks be $\ell_0=\lfloor n/m\rfloor$,
and set $M_0=\ell_0m^2$ and $k=\max(\ell_0,2)$.
Then $q\ge k$ and $2k<D$. Write $n=\ell_0m+d$,
where $0\le d<m$; then
$2M_0-D=m(\ell_0m-d)\ge m$.
In particular, $M_0>D/2$.

If a number is an eigenvalue of $T(g)$ for every $g$,
we call it a \emph{constant root}.
Taking $g=I$ shows that it must be an eigenvalue of $\Lambda$.
The remaining eigenvalue branches are called \emph{varying roots}.

\smclaim{Lemma S5 (Permutations of the varying roots)}
Let $\U$ be the set of all $g$ for which the number of distinct eigenvalues of $T(g)$ attains its maximum.
On $\U$, all varying roots are simple,
and their number $M$ satisfies $M\ge M_0$.
The permutation group obtained by analytic continuation along closed paths in $\U$
contains the alternating group $A_M$ on these $M$ varying roots.

\tc{Proof.}
We first realize arbitrary permutations of a selected set of $M_0$ roots,
without restricting how the remaining roots vary.
We then prove that the action of the permutation group on all varying roots is transitive,
and construct the required alternating subgroup from it.

\tc{The regular locus.}
Let $z_a$ be the distinct roots, with multiplicities $n_a$.
Let $V_{ia}=z_a^i$, where $0\le i<D$. Then
\[
  (\Tr T^{i+j})_{0\le i,j<D}=V\diag(n_a)V^T .
\]
This identity holds even if $T$ is not diagonalizable.
Since $V$ is injective and $V^T$ is surjective,
the rank of the matrix on the left-hand side is exactly the number of distinct roots.
Therefore, the set $\U$ of points where this matrix attains its maximum rank is a nonempty Zariski open set.
A complex line through any two points of $\U$ has at most finitely many intersections with its complement,
so $\U$ is path-connected.

In a neighborhood of any point in $\U$, separate the distinct roots by closed curves.
Since the number of distinct roots has already attained its maximum, no group of multiple roots can split further.
The rank of the corresponding contour projector $\Pi_a$ is locally constant at $n_a$,
so the eigenvalue $\Tr(T\Pi_a)/n_a$ is holomorphic.
If some eigenvalue branch is locally identically equal to $\lambda$,
then $\det(\lambda I-T(g))$ vanishes identically on the whole $\GL_D(\CC)$.
Under analytic continuation along any closed path, this root remains unchanged.
The remaining roots also preserve their respective multiplicities during analytic continuation.

\tc{Linear families.}
Let $E_{ij}$ denote the $D\times D$ matrix units.
Choose $k$ pairwise disjoint ordered pairs of indices $(i_j,h_j)$,
each satisfying $\lambda_{i_j}\ne\lambda_{h_j}$, and set
\[
 B(c)=\sum_j\frac{c_j E_{i_j h_j}}{\lambda_{h_j}-\lambda_{i_j}},
 \quad u_j=g e_{i_j},\quad v_j^T=e_{h_j}^Tg^{-1}.
\]
Here the superscript $T$ denotes the ordinary transpose, so the contraction between row and column vectors is bilinear.
Since the index pairs are disjoint,
$B^2=B\Lambda B=0$ and $(I+tB)^{-1}=I-tB$.
Using $[B,\Lambda]=\sum_j c_j E_{i_j h_j}$,
for any $t\in\CC\setminus\{0\}$ we obtain
\begin{equation}
 t^{-1}T(g(I+tB(c)))=N^\Gamma+t^{-1}T(g),\qquad
                  N=\sum_j c_j u_j v_j^T.
 \label{sm:eq:4}
\end{equation}

Group the indices corresponding to the same eigenvalue into one class.
Choose an ordered pair of indices such that one index belongs to a class of maximum multiplicity
and the other lies outside that class.
Taking this as the first pair, one can always complete it to $k$ pairwise disjoint pairs of indices
with each pair corresponding to different eigenvalues.
Indeed, after removing the first pair, the maximum multiplicity among the remaining classes is at most $D-k-1$.
This is because $h\le D-k$, and when $h=D-k>D/2$,
the class of maximum multiplicity is unique and exactly one index has been removed from it.
At this point there remain $D-2\ge 2(k-1)$ indices.

In general, suppose there are $N\ge2a$ indices and each class contains at most $N-a$ indices.
If the largest class contains at least $a$ indices,
take $a$ indices from it and pair them respectively with $a$ indices outside that class.
Otherwise, arrange the indices of the same class consecutively,
and pair the $j$-th index with the $(j+a)$-th index for $1\le j\le a$.
Since each class contains fewer than $a$ indices, each pair must belong to different classes.
Here it suffices to take $a=k-1$.

\subsection{Completing the column and row frames}\label{sm:sec:7}
Let the column vectors $u_j$ be linearly independent and the row vectors $v_j^T$ also be linearly independent,
with $v_j^Tu_i=0$ for all $i,j$.
To construct $g$ in Eq.~\eqref{sm:eq:4},
first extend these column vectors to a basis of the common kernel of the row vectors,
and then insert the columns of a right inverse of the matrix formed by these row vectors into the specified positions.
Locally, this construction can be carried out once nonzero pivot minors are chosen.
All completions satisfying the requirements form a path-connected space.
Indeed, the choice of the remaining basis vectors in the common kernel can be described by an invertible complementary matrix block
and some arbitrary parameters, while all right inverses form an affine space.
These parameters give a local trivialization on each pivot chart.
Therefore, a path can be lifted piece by piece within the various coordinate neighborhoods along the way,
taking the endpoint of the previous piece as the starting point of the next.
For a closed path, it suffices to connect the two endpoints of the lifted path within the same fiber
while keeping $N$ unchanged.
The same argument applies when only the first pair of row and column vectors is specified.

Vectorize matrices row by row, namely
$\vecr(Y)=\sum_{a,\alpha}Y_{a\alpha}\ket a\otimes\ket\alpha$.
On Bob's side, choose $\ell_0$ pairwise disjoint coordinate blocks,
each containing $m$ coordinates. On the $i$-th block, take
\[
  u_i=\vecr(I_m),\quad v_i=\vecr(\diag(z_{i1},\ldots,z_{im})),
       \qquad \sum_a z_{ia}=0,\qquad c_i=1
\]
and set all components outside the block to zero.
If $\ell_0=1$, set $c_2=0$; the remaining row and column vectors may be chosen arbitrarily
as long as they satisfy the completion conditions.

After taking the partial transpose of $\vecr(A)\vecr(B)^T$,
its $(a\alpha,b\beta)$ matrix element is $A_{a\beta}B_{b\alpha}$,
so the corresponding matrix map is $Y\mapsto AY^TB$.
In the $i$-th block, the diagonal basis vector $\ket{aa}$ is mapped to $z_{ia}\ket{aa}$,
while the off-diagonal basis vector $\ket{ab}$ is mapped to $z_{ia}\ket{ba}$.
Therefore, the $M_0$ roots of $N^\Gamma$ on these blocks are
\begin{equation}
 d_{ia}=z_{ia},\qquad
      p^\pm_{i,ab}=\pm\sqrt{z_{ia}z_{ib}}\quad(a<b).
 \label{sm:eq:5}
\end{equation}
All remaining roots are zero.
On each hyperplane determined by the zero-trace condition,
the nonzero coordinate linear forms are pairwise non-proportional.
By unique factorization, distinct quadratic monomials cannot be identically equal,
including the squares of the coordinates.
Therefore, the initial parameters can be chosen so that these roots in all blocks are nonzero and pairwise distinct,
even when roots from different blocks are considered.

In the direct product of the above hyperplanes, the set of parameters for which all roots in Eq.~\eqref{sm:eq:5}
are nonzero and simple is path-connected.
Indeed, any two points can be connected by a complex line,
detouring around exceptional points encountered along the way.
Starting from a base point at which the roots have been labeled, analytic continuation
allows the positive and negative signs of any pair of square roots to be exchanged.
Specifically, choose a point in general position on the hyperplane where one coordinate is zero,
let that coordinate go once around zero, and simultaneously adjust another coordinate that is always nonzero
so as to maintain the zero-trace condition.
As long as the center and the transverse complex line are chosen sufficiently generically,
one can find a sufficiently small transverse disk containing no exceptional point other than the center.

Other square roots containing that coordinate may also change sign,
but the labels of all diagonal roots remain unchanged.
Since conjugating a transposition yields the transposition exchanging the images of the original two labels under the conjugating permutation,
for a transposition exchanging a diagonal root and a square root,
the above conjugation changes only the sign of the square root in that transposition.

\subsection{Isolated double eigenvalues}\label{sm:sec:8}
To exchange two roots, it suffices to consider a two- or three-dimensional invariant subspace.
Let $|i;ab\rangle$ denote the basis vector whose coordinate on Alice's side is $a$
and whose coordinate on Bob's side is the $b$-th coordinate in the $i$-th block.
Here $E_{ab}$ denotes the $m\times m$ matrix units;
all matrices below act on column vectors.
Suppose a row vector is nonzero only in the $i$-th block and corresponds to the diagonal matrix $Z_i$.
Then restore the components of its paired column vector in the $h$-th block to a matrix, denoted by $A_{ih}$.
When all coefficients are $1$, the output on the $i$-th block is $\sum_h A_{ih}Y_h^T Z_i$.
From this expression one sees that the compensating diagonal entries introduced below to satisfy the constraints
do not affect the matrix elements under consideration.

\tc{Two different blocks.}
Fix $a\ne b$ and $i\ne j$, take $z_{ja}=2,z_{jb}=1/2$,
and let $z_{ia}$ approach $2$ or $1$, respectively.
Within each block, subject to the condition that the sum of the coordinates is zero,
choose the remaining coordinates in general position.
Since each block still has at least two remaining coordinates and their sum is a fixed nonzero constant,
the corresponding affine coordinate functions are all nonconstant and pairwise non-proportional.
Following the factorization argument of Section~\ref{sm:sec:7},
one sees that these constraints do not force other roots to coincide.
The remaining blocks can be chosen independently.

Change $z_{ia}$ by $x$ and simultaneously adjust another coordinate to maintain the zero-trace condition.
Add $y\vecr(C)$ to the $j$-th block of $u_i$,
and add $y\vecr(D_0)$ to the $i$-th block of $u_j$.

When $z_{ia}=2+x$, take $C,D_0$ to be diagonal matrices,
set the $aa$-th diagonal entry of both to $1$,
leave one other diagonal entry undetermined in each, and set all remaining entries to zero.
Adjust these two undetermined diagonal entries so that
$\sum_l z_{jl} C_{ll}=\sum_l z_{il}(D_0)_{ll}=0$.
The matrices chosen in this way are analytic near $x=0$ and still satisfy the constraints between the row and column vectors.
At $x=y=0$, $d_{ia}$ and $d_{ja}$ coincide at $2$.
In the basis $|i;aa\rangle,|j;aa\rangle$,
the restriction to the corresponding invariant subspace is
\[
 R_1(x,y)=\begin{pmatrix}2+x&(2+x)y\\ 2y&2\end{pmatrix}.
\]

When $z_{ia}=1+x$, take $C=E_{ab}$ and $D_0=E_{ba}$.
At $x=y=0$, $d_{ia}$ and $p^+_{j,ab}$ coincide at $1$.
Ordering the basis vectors as $|i;aa\rangle,|j;ab\rangle,|j;ba\rangle$,
the corresponding restriction is
\[
 R_2(x,y)=\begin{pmatrix}1+x&(1+x)y&0\\0&0&1/2\\2y&2&0\end{pmatrix}.
\]
Conjugating the above transposition by the permutation corresponding to the closed path in Section~\ref{sm:sec:7}
that changes the sign of a square root realizes the exchange of $d_{ia}$ and $p^-_{j,ab}$.

\tc{A single block.}
When $\ell_0=1$, omit the block label and take three distinct indices $i,j,l$.
To make $d_i$ and $p^+_{jl}$ coincide at $1$,
set $z_i=1,z_j=2+x,z_l=1/2$, and compensate with a fourth coordinate.
When $m=4$, the fourth coordinate is $-7/2-x$,
and no other roots coincide at $x=0$.
When $m>4$, choose the remaining coordinates in general position
with their sum equal to $-7/2-x$.
For the second pair of row and column vectors in Eq.~\eqref{sm:eq:4}, take
\[
 u_2=\vecr(E_{il}+E_{li}),\quad v_2=\vecr(E_{ji}+E_{ij}),\quad c_2=y.
\]
Then all contractions between the row and column vectors vanish.
When $c_2=0$, after fixing only the first pair of row and column vectors,
one can continuously move the second pair along a path in the corresponding completion fiber
to the above position without changing the slope.
Ordering the basis vectors as $|ii\rangle,|jl\rangle,|lj\rangle$,
the corresponding restriction is
\[
 R_3(x,y)=\begin{pmatrix}1&y&0\\0&0&1/2\\y&2+x&0\end{pmatrix}.
\]
All three constructions above involve only the chosen complete blocks,
so the unused coordinates on Bob's side contribute only zero roots.

\subsection{From local exchanges to loops on the orbit}\label{sm:sec:9}
Let the characteristic polynomials of the three restricted matrices in Section~\ref{sm:sec:8} be
$P_j(z,x,y)=\det[zI-R_j(x,y)]$. A direct computation gives
\[
 \begin{aligned}
 P_1&=(z-2-x)(z-2)-2(2+x)y^2,\\
 P_2&=(z-1-x)(z^2-1)-(1+x)y^2,\\
 P_3&=(z-1)(z^2-1-x/2)-y^2/2 .
 \end{aligned}
\]
When $x=y=0$, the double roots of the three polynomials are $z_*=2,1,1$, respectively.
Since the remaining matrix entries have been chosen as above,
the multiplicities of these roots in the original matrix are also exactly two.
Therefore, after quotienting out the corresponding invariant subspace,
the characteristic polynomial of the induced operator on the quotient space is nonzero near this root.
For each $P_j$, let
$f_j(w,\xi,y)=P_j(z_*+yw,y\xi,y)/y^2$.
$y=0$ is a removable singularity, and the limits of the three functions as $y\to0$ are, respectively,
\[
 w(w-\xi)-4,\qquad 2w(w-\xi)-1,\qquad
 2w^2-\xi w/2-1/2.
\]
Their discriminants with respect to $w$ are $\xi^2+16$, $4\xi^2+8$,
and $\xi^2/4+4$, respectively.
At each zero of each discriminant, the corresponding double root satisfies
$(f_j)_\xi(f_j)_{ww}\ne0$.
This product is exactly the Jacobian determinant of $(f_j,(f_j)_w)$ with respect to $(\xi,w)$
at the double root.
By the implicit function theorem, this solution can be continued to sufficiently small nonzero $y$.
For such a fixed $y$, near the critical point $\xi$ can be written as a function of $w$,
and at the critical point we have $\xi'=0$,
$\xi''=-(f_j)_{ww}/(f_j)_\xi\ne0$.
Therefore, going once around a small closed path around this critical value
exchanges exactly the two nearby roots.

To take the diagonal configuration as the base point of this closed path,
use one disk to separate these two roots from all the remaining roots,
and place each of the other selected roots in its own disk,
with all disks away from the origin.
The coefficients of the quadratic factor corresponding to these two roots can be obtained from the power sums of the roots computed by contour integration,
and are therefore holomorphic.
When $y=0$ and $x$ is sufficiently small and nonzero, the discriminant of this quadratic factor is nonzero.
In a sufficiently small ball, connect such a point to the above closed path along a complex line,
avoiding the isolated zeros of the discriminant.
Those roots outside the blocks that are always zero do not affect this construction.

Take the roots in Eq.~\eqref{sm:eq:5} as vertices and connect two roots by an edge if they can be exchanged as above;
the resulting graph is connected.
When there is only one block, since $m\ge4$,
for any two diagonal roots one can always choose two more indices from the remaining ones
so that the corresponding square roots are common neighbors of these two diagonal roots.
When there are multiple blocks, interchanging the roles of $a,b$ and choosing the appropriate sign by conjugation
allows both diagonal roots $d_{ia},d_{ib}$ in block $i$
to be connected to the same square root $p^\pm_{j,ab}$ in another block $j$.
Diagonal roots with the same index in different blocks are also connected to each other.
Moreover, regardless of whether the positive or negative sign is taken, every square root is adjacent to some diagonal root.
Therefore, the transpositions corresponding to the edges of this connected graph
generate the symmetric group on all selected labels.

\tc{Control of the remaining roots.}
In the $(g,c)$ parameter space, choose finitely many of the above closed paths with a common base point,
and close the lifted paths by the method of Section~\ref{sm:sec:7}.
The union of these closed paths is compact; on it, the pairwise distances among the selected $M_0$ roots
and their distances to the origin have a common positive lower bound.
The error term $T(g)/t$ in Eq.~\eqref{sm:eq:4} tends to zero uniformly.
Cover these closed paths with finitely many sufficiently short path segments;
on each segment, the characteristic polynomials converge uniformly on the boundaries of the isolating disks.
By Rouch\'e's theorem, each selected disk still contains exactly one simple root,
and the correspondence between the roots at the endpoints of adjacent path segments remains unchanged.
Therefore, for all sufficiently large real $t$,
the permutations produced by the above closed paths remain unchanged.

The path $g(I+tB)$ need not lie entirely in $\U$.
Fix a sufficiently large $t$; after choosing the isolating disks,
approximate these paths by polygonal lines inside $\U$,
making small detours along complex lines where necessary,
and move the common base point of all paths to the same nearby regular point.
This is because $\U$ is dense, and a complex line through any two regular vertices
contains only finitely many points outside $\U$.
As long as the vertices of the polygonal lines are chosen sufficiently close to the original paths
and the detours are sufficiently small,
the number of roots in each disk and their correspondence remain unchanged.
If an endpoint is itself a regular point, it can be kept fixed.

When $t$ is sufficiently large, the moduli of the selected $M_0$ roots
all exceed the moduli of all possible constant roots,
so they are all varying roots.
The subgroup obtained by the above construction acts on these $M_0$ roots as $S_{M_0}$.

\subsection{A putative second orbit}\label{sm:sec:10}
Assume that the varying roots belong to more than one orbit.
Choose an orbit of size $s_0\le D/2$,
continue it analytically along a path to $g\in\U$, and denote the resulting set of labels by $\mathcal I_g$.
Since analytic continuation along any closed path preserves this orbit,
$\mathcal I_g$ is independent of the choice of path.
Therefore, although the labels may be permuted among themselves, the coefficients of the polynomial
\[
 J_g(z)=\prod_{a\in\mathcal I_g}(z-z_a(g))
\]
are still single-valued holomorphic functions on $\U$.

Fix the class of indices corresponding to an eigenvalue of maximum multiplicity.
Choose an ordered pair of indices such that one index belongs to this class and the other lies outside it,
and then, following the method of Section~\ref{sm:sec:6}, extend it to $k$ pairwise disjoint pairs of indices
with each pair corresponding to different eigenvalues.
At the common base point of the closed paths realizing the exchanges,
use the block configuration given in Section~\ref{sm:sec:7}.
Near this base point, let $g$ and the first $\ell_0$ coefficients vary independently.
If $\ell_0=1$, then take $c_2=0$ throughout the lines considered below.
By Eq.~\eqref{sm:eq:4},
\[
 g_t=g(I+tB(c)),\qquad T(g_t)=T(g)+tN^\Gamma,\qquad
 N^\Gamma=\sum_{j=1}^{\ell_0}c_j(u_jv_j^T)^\Gamma .
\]
Write $u_j=\vecr(A_j)$ and $v_j=\vecr(Z_j)$.
By Section~\ref{sm:sec:7}, the matrix map corresponding to $(u_jv_j^T)^\Gamma$ is
$Y\mapsto A_jY^TZ_j$.
Since this map can be factored as first mapping $Y$ to the $m\times m$ matrix
$A_jY^T$ and then multiplying on the right by $Z_j$, each term has rank at most $m^2$,
and hence $\operatorname{rank}N^\Gamma\le M_0$.
At the base point, $N^\Gamma$ has $M_0$ pairwise distinct nonzero roots.
Taking a sufficiently small product of open balls near the base point,
these roots always remain in pairwise disjoint disks away from the origin.
Therefore, throughout this neighborhood, the rank of $N^\Gamma$ is exactly $M_0$.
Since the remaining $D-M_0$ roots are all zero and
$\dim\ker N^\Gamma=D-M_0$, $N^\Gamma$ is diagonalizable.

Take any $(g,c)$ in the above neighborhood with $g\in\U$.
Except for finitely many complex numbers $t$, we have $g_t\in\U$.
Starting from $(g,c)$, move along a straight line segment to the base point,
go around each of the closed paths realizing an exchange, and then return along the original segment.
For each path obtained in this way, the isolating-disk argument of Section~\ref{sm:sec:9}
can still be applied while keeping the regular endpoint $g_t$ fixed.
Therefore, when the positive real number $t$ is sufficiently large,
the $M_0$ roots of $T(g_t)$ that tend to nonzero limits after division by $t$
can be permuted arbitrarily.
Since $s_0\le D/2<M_0$, none of these labels belongs to $\mathcal I_{g_t}$.
If $M_0=D$, a contradiction has already been obtained at this point.

\subsection{Bounds along a single line and the alternating subgroup}\label{sm:sec:10a}
In the basis that diagonalizes $N^\Gamma$, write the above matrix pencil as
$t\diag(\theta_i)+C_0$.
For any eigenvalue $z$, examining the component of largest modulus in the corresponding eigenvector gives
$\min_i|z-t\theta_i|\le\max_i\sum_j|(C_0)_{ij}|$.
For the remaining roots, $z/t\to0$, so when the positive real number $t$ is sufficiently large,
the index $i$ attaining the minimum on the left-hand side must satisfy $\theta_i=0$.
Therefore, all roots of $J_{g_t}$ are bounded along this ray.

For $1\le\ell\le s_0$, let $a_\ell(g)$ denote the coefficient of $z^{s_0-\ell}$ in $J_g$.
Since the moduli of the roots of $J_{g_t}$ do not exceed the operator norm of $T(g)+tN^\Gamma$,
the singularities of $a_\ell(g_t)$ at the finitely many exceptional points are all removable,
and its growth order is $O((1+|t|)^\ell)$.
By Cauchy's estimates, $a_\ell(g_t)$ is a polynomial in $t$.
Since it is bounded on the positive real axis, it can only be constant.
Differentiating at $t=0$ gives
\[
 0=(d a_\ell)_g(gB(c))=\sum_{j=1}^{\ell_0}
 \frac{c_j}{\lambda_{h_j}-\lambda_{i_j}}\,(d a_\ell)_g(gE_{i_jh_j}).
\]
Since the coefficients $c_j$ can vary independently on an open set, their respective coefficients must vanish.
The first pair of indices can be chosen arbitrarily. Therefore, for any ordered pair of indices $(i,j)$
with one index inside the above index class and the other outside it,
the vector field $X_{ij}(g)=gE_{ij}$
satisfies $X_{ij}a_\ell=0$, at least on some nonempty open subset of $\U$.
This open subset may depend on the choice of the pair of indices.
By holomorphicity and connectedness, each of the above equalities holds on all of $\U$.

Since both directions of the index pair can be chosen,
for any two distinct indices $i,j$ both in this index class or both outside it,
it suffices to choose an index $a$ from the other side and then use the Lie bracket relation
$[X_{ia},X_{aj}]=X_{ij}$ to obtain $X_{ij}a_\ell=0$.
On the other hand, multiplying $g$ on the right by an invertible diagonal matrix does not change $T(g)$.
Therefore, the derivative of $a_\ell$ along every tangent direction vanishes,
so $J_g$ is independent of $g$,
contradicting the fact that the chosen orbit consists of varying roots.

It follows that all varying roots belong to the same orbit.
Since the $M_0$ roots selected above are all simple, the remaining varying roots are also simple.
Let their total number be $M$.
The subgroup constructed in Section~\ref{sm:sec:9} is contained in
$S_{M_0}\times S_{M-M_0}$, and its projection onto the first factor is the full $S_{M_0}$.
Denote this subgroup by $H_0$, and let $N_0$ be the kernel of its action on the remaining $M-M_0$ labels.
The image of the second projection is isomorphic to $H_0/N_0$.
Therefore $|H_0|\ge M_0!$ and $|H_0/N_0|\le(M-M_0)!$, and hence
\[
 |N_0|=\frac{|H_0|}{|H_0/N_0|}\ge\frac{M_0!}{(M-M_0)!}>1
 \qquad (2M_0>M).
\]
The restriction of the first projection to $N_0$ is injective,
and its image is a nontrivial normal subgroup of $S_{M_0}$.
This normal subgroup must contain $A_{M_0}$.
Indeed, take any nonidentity element in it and a transposition that does not commute with it;
their commutator is either a 3-cycle or a product of two disjoint transpositions.
In the latter case, introduce a new label and take one more commutator with a suitable transposition to obtain a 3-cycle.
Conjugation then yields all 3-cycles.

Thus we have obtained an alternating group $A_{M_0}$ acting only on the selected $M_0$ labels
while keeping the remaining labels fixed.
By transitivity, the images of the set formed by these $M_0$ labels under the various conjugations
cover all labels of the varying roots,
and any two such sets have at least $2M_0-M\ge m$ common labels.

Each time a new label is added, choose two labels from the intersection of the old and new sets,
and form a 3-cycle with this new label.
Since the original set contains at least four labels, the alternating group on it
is 2-transitive, because one can always use two unused labels to adjust the parity of a permutation.
By conjugation, one obtains 3-cycles formed by this new label and any two old labels.
Together with the 3-cycles on the original set, these generate the
alternating group on the enlarged set. Adding the remaining labels one by one proves Lemma~S5.\proofend

\section{The spectral constraints force minimality}\label{sm:sec:partition}
\subsection{Restrictions on the spectral partition}\label{sm:sec:11}
\smclaim{Lemma S6 (Minimality at fixed spectrum)}
Fix the spectrum $\Lambda$ and assume $q\ge p$.
Under the Haar measure, for almost all $U$ for which $\rho=U\Lambda U^\dagger$
is entangled, $\rho$ is a minimal state.
The corresponding exceptional set is independent of the choice of return and target state.

\tc{Proof.}
The cases $m=2,3$ were discussed in Section~\ref{sm:sec:5}.
For $m\ge4$, this section first considers the case $q\ge\max(p,2)$;
the case $q=1$ is deferred to Section~\ref{sm:sec:square}.

\tc{Common exceptional set.}
A real basis of the space of skew-Hermitian matrices is also a complex basis of the space of all matrices.
In the corresponding exponential coordinates, if a holomorphic function vanishes identically on an open subset of the unitary group,
then applying the identity theorem for functions of one complex variable to each coordinate in turn shows that
the function also vanishes identically in a complex neighborhood.
In particular, let $r_*$ be the maximal rank of the moment matrix in Section~\ref{sm:sec:6}. No minor of order $r_*$ that is nonzero somewhere can vanish identically on all unitary frames.
Since its squared modulus is a real-analytic function, its zero set has Haar measure zero~\cite{sm:zero}.
Therefore, $\U$ has full Haar measure in the unitary group.

Cover the unitary matrices in $\U$ by countably many connected local coordinate neighborhoods,
so that analytic branches of the roots can be chosen in each neighborhood.
By the same argument, one can exclude the cases where a varying root coincides with zero or with any eigenvalue of the initial state.
In each coordinate neighborhood, assign to each constant root a number of positions equal to its multiplicity.
There are only finitely many ways to distribute these $D$ positions among the various types, groups, and unused directions.
The integer $e_G$ takes values between $1$ and $D$,
and by Lemma~S3, $w$ and $w^2\Tr x^2$ can also take only finitely many values.
For each choice, compute the difference between the left-hand and right-hand sides of the \emph{last two} equalities in Eq.~\eqref{sm:eq:3}. If some difference is not identically zero in that coordinate neighborhood,
remove its zero set.

The countable union of the above null sets is still a Haar null set.
Since this exceptional set is determined before any channel or target state is chosen,
it applies to all channels and target states.
At any remaining point, each of the last two equalities in Eq.~\eqref{sm:eq:3} that holds there
is a holomorphic identity in a neighborhood and remains valid under analytic continuation along any closed path in $\U$.
Here analytic continuation is applied only to polynomial identities in the roots, with their coefficients kept fixed.
The Kraus operators, $\nu_G$, and the sign conditions are used only at the original unitary matrix.
Now fix an entangled state outside the exceptional set, assume $v(\rho)<f(\rho)$,
and choose a minimizing return.

\tc{From even permutations to arbitrary permutations.}
Let $z=(z_1,\ldots,z_M)$ denote all varying roots.
By Lemma~S5, the above identities hold for any even permutation of these $M\ge M_0\ge16$ roots.
Since the degree of the identities is at most two, this alone suffices to extend them to all permutations.
After fixing all constant roots, the difference $P$ between the two sides of any equality
is a real-coefficient polynomial. Each monomial in $P^2$ involves at most four positions.
When $M\ge6$, regardless of how the roots are assigned to these positions,
one can always swap two positions not involved and pair all completions of the remaining positions
according to the parity of the permutation.
Therefore
\begin{equation}
 0=\frac1{|A_M|}\sum_{\pi\in A_M} P(\pi z)^2
   =\frac1{M!}\sum_{\pi\in S_M}P(\pi z)^2 .
 \label{sm:eq:parity}
\end{equation}
Since all roots are real at the given unitary matrix, each term on the right-hand side is nonnegative,
so the two identities hold for arbitrary permutations.

\tc{Possible grouping patterns.}
At this point all varying roots are nonzero, so every varying root must belong to some group.
By the linear identity, all varying roots must belong to the same type.
Otherwise, if some type contained only part of the varying roots,
swapping any one of them with another varying root outside that type
would change the sum of the roots in that type.

Suppose two groups $G,J$ in this type contain varying roots $u,v$, respectively.
Let $a_G=1/e_G$, and let $S_G,S_J$ denote the sums of the remaining roots in the two groups.
In the quadratic identity, swap $u,v$, subtract the equality before the swap from the equality after the swap,
and divide by $u-v$ to obtain
\begin{equation}
 (a_G-a_J)(u+v)+2a_G S_G-2a_J S_J=0 .
 \label{sm:eq:swap}
\end{equation}
If $G$ contains another varying root $u'$, write $S_G=u'+C$.
After swapping $u,u'$, $u$ in the above equation becomes $u'$, and $S_G$ becomes $u+C$.
Subtracting the two equations gives $(a_G+a_J)(u'-u)=0$.
This contradicts $u'\ne u$ and $a_G,a_J>0$.
Therefore, there are only two grouping patterns.
Either no two varying roots lie in the same group (Section~\ref{sm:sec:11a}),
or all varying roots belong to the same group (Section~\ref{sm:sec:11b}).

\tc{Constant roots in the two grouping patterns.}
First determine the subspace $K$ spanned at the physical point by the eigenspaces of all constant roots.
If no constant root exists, set $K=\{0\}$.
When $n=m$, since $M_0=D$, no constant root can exist.
In the following consider the case $n>m$.
If a constant root $\lambda$ exists,
let $\Pi$ be the orthogonal projection at the physical point onto the corresponding eigenspace $K_\lambda$.
For an arbitrary skew-Hermitian matrix $L_0$, let
$\rho(t)=e^{tL_0}\rho e^{-tL_0}$ and $T(t)=\rho(t)^\Gamma$.
Since the group of roots corresponding to $\lambda$ is separated from the remaining roots,
the corresponding spectral projection $\Pi(t)$ is differentiable with respect to $t$.
Differentiating $T(t)\Pi(t)=\lambda\Pi(t)$ at $t=0$
and then multiplying from the left by $\Pi$ gives $\Pi\dot T\Pi=0$.
Therefore, for arbitrary $y,y'\in K_\lambda$,
\[
 0=\langle y'|[L_0,\rho]^\Gamma|y\rangle
  =\Tr\!\left[(|y\rangle\langle y'|)^\Gamma[L_0,\rho]\right]
  =\Tr\!\left([\rho,(|y\rangle\langle y'|)^\Gamma]L_0\right).
\]
Here we used the self-adjointness of $\Gamma$ with respect to the bilinear trace pairing.
Since the above expression is complex linear in $L_0$ and the trace pairing is nondegenerate,
$[\rho,(|y\rangle\langle y'|)^\Gamma]=0$.

For nonzero vectors $y,y'$, take their Schmidt decompositions
$y=\sum_i s_i a_i\otimes b_i$ and
$y'=\sum_j t_j a'_j\otimes b'_j$,
with all Schmidt coefficients positive. Then
\[
 (|y\rangle\langle y'|)^\Gamma
 =\sum_{ij}s_i t_j\,|a_i\otimes\bar b'_j\rangle
                  \langle a'_j\otimes\bar b_i| .
\]
The two sets of vectors in the above expression are each orthonormal,
so the range of this operator is exactly $U_y\otimes\bar V_{y'}$,
where $U_y,V_y$ are the support spaces of $y$ on Alice's and Bob's sides, respectively.
Since $\dim V_{y'}\le m<n$, this range is a proper subspace.
By the commutation relation above, it is invariant under the Hermitian operator $\rho$,
and hence is a reducing subspace of $\rho$.
According to Lemma~S4, the restriction of $\rho$ to this subspace is a scalar operator.

By the dimension count for rays in Section~\ref{sm:sec:4},
any eigenspace containing a product ray has dimension at least
$(m-1)(n-1)+1>D/2$.
Therefore, all these rectangles must lie in the same eigenspace of the initial state.
Take $y=y'$ with $\|y\|=1$. Since the trace of the partially transposed projection operator is still $1$,
from
$\Tr[\rho(|y\rangle\langle y|)^\Gamma]=\langle y|T|y\rangle=\lambda$
one sees that the eigenvalue corresponding to this eigenspace is exactly $\lambda$.
This also rules out the existence of a second distinct constant root.
Let $K=K_\lambda$. Then
\begin{equation}
 K\subseteq U_K\otimes V_K,\qquad
 R_0=U_K\otimes\bar V_K\subseteq\ker(\rho-\lambda I).
 \label{sm:eq:6}
\end{equation}
Here $U_K$ and $V_K$ are the subspaces spanned by the $U_y$ and $V_y$ corresponding to all $y\in K$, respectively.
Letting $y,y'$ vary independently in $K$,
the ranges $U_y\otimes\bar V_{y'}$ span exactly $R_0$.
Since $q\ge p>0$, $R_0$ is a proper rectangle.

\subsection{Excluding separate groups of varying roots}\label{sm:sec:11a}
First assume that no two varying roots lie in the same group.
Then $S_G$ and $S_J$ contain only constant roots.
In Eq.~\eqref{sm:eq:swap}, keep $v$ fixed and replace $u$ by a third varying root.
Subtracting the two equations gives $a_G=a_J$; substituting back into the original equation then gives $S_G=S_J$.
Since $D-M<M$, at least one of these $M$ groups contains no constant root.
Hence the constant roots in each such group sum to zero.
By Lemma~S3, at the physical point the roots in each of these groups are
either all positive or all negative. Thus each such group is a singleton.

By the intertwining relation, every $V_j^\#$ of this type
embeds the eigenspace of $x^\Gamma$ corresponding to $\nu_G$
into the eigenspace of $S'$ on $W'$ corresponding to the same eigenvalue.
Therefore $1\le e_G\le |G|$.
When a group contains only one root, these two eigenspaces are both one-dimensional,
so the eigenlines corresponding to this eigenvalue coincide completely for all copies.
The eigenlines corresponding to the varying roots span $K^\perp$.
Therefore, the rectangle occupied by \emph{every} conjugate copy of this type
contains $K^\perp$.

If $K=\{0\}$, then this rectangle already fills the entire system.
Otherwise, by Hermiticity,
$K^\perp=\ran[(\rho-\lambda I)^\Gamma]$.
For any Hermitian operator $X$ and rectangular projection operator $P=P_A\otimes P_B$,
we have
\[
 X=PXP\quad\Longleftrightarrow\quad
 X^\Gamma=(P_A\otimes\bar P_B)X^\Gamma(P_A\otimes\bar P_B).
\]
Since the eigenvalue $\lambda$ determined above is the unique eigenvalue of the initial state with maximum multiplicity,
$\ran(\rho-\lambda I)$ is a $q$-dimensional subspace in general position.
Since $q\ge p$, by Section~\ref{sm:sec:4},
it has full local supports.
By the equivalence above, $K^\perp$ also has full local supports.
Therefore, the rectangle of every copy must fill the entire system.
According to the conclusion of Section~\ref{sm:sec:2}, this contradicts the assumption that $\rho$ is not a minimal state.

\subsection{Excluding a single group of varying roots}\label{sm:sec:11b}
Now assume that all varying roots belong to the same group, with corresponding eigenvalue $\nu$.
For the type to which this group belongs, denote the operator $S'$ defined in Section~\ref{sm:sec:3}
by $S'_{*}$. Its action on $K^\perp$ is $\nu I$.
Since $\rho$ is entangled, at least one type is entangled.
Take any entangled type and let $x$ be its representative state.
If all varying roots belong to this type, then by the intertwining relation,
for every copy we have
\[
 V_j^\#\ran(x^\Gamma-\nu I)\subseteq K .
\]
Indeed, since $S'_{*}$ is a Hermitian operator,
the range of $V_j^\#(x^\Gamma-\nu I)=(S'_{*}-\nu I)V_j^\#$
is orthogonal to $K^\perp$.
If another type is chosen, then by the orthogonality between the conjugate rectangles,
we directly obtain $\ran V_j^\#\subseteq K$.

The Hermitian operator $x^\Gamma-\nu I$ cannot be zero; otherwise $x$ would be the maximally mixed state.
Within the rectangle containing the representative state $x$,
the range of this operator has full local supports.
Taking Alice's side as an example, if its local support space were a proper subspace,
then $x^\Gamma$ would commute with the corresponding nontrivial local projection,
and hence $x$ would also commute with that projection.
The case on Bob's side is similar, except that when undoing the partial transpose,
the corresponding projection must be complex conjugated.
Both cases contradict local irreducibility.
This also rules out the possibility $K=\{0\}$.

For $K\ne\{0\}$, examining the local support spaces on both sides of the above inclusion gives
$\ran C_j\subseteq U_K$ and $\ran\bar D_j\subseteq V_K$.
Therefore, before taking the complex conjugate, the rectangle occupied by every copy of this entangled type
is contained in $R_0$ of Eq.~\eqref{sm:eq:6}.

Let $P_0$ be the orthogonal projection onto $R_0$.
By Section~\ref{sm:sec:2}, the Kraus operator $K_i$ producing this type
vanishes on the rectangles of all other types.
Since $\rho P_0=\lambda P_0$, we can write $\rho$ as
\[
 \rho=\lambda P_0+(I-P_0)\rho(I-P_0).
\]
The range of the second term is contained in $\supp\rho$
and is orthogonal to the rectangles occupied by all copies of the chosen type.
Since $\supp\rho$ is contained in the orthogonal direct sum of the subspaces spanned by the various types,
the range of the second term can only lie in the subspace spanned by the remaining types.
Hence
\[
 K_i\rho K_i^\dagger=\lambda K_iP_0K_i^\dagger .
\]
If $\lambda=0$, the probability of this branch is zero.
If $\lambda>0$, since both $K_i$ and $P_0$ are product operators,
any nonzero output of this branch must be a product state.
Therefore, no positive-probability branch can yield an entangled state.
This proves the case $m\ge4$ and $q\ge\max(p,2)$.

\section{A square system with one exceptional eigenvalue}\label{sm:sec:square}
\subsection{The local overlaps of an entangled branch}\label{sm:sec:12}
When $q=1$, $q\ge p$ implies $m=n$. Since there is only one exceptional index,
one cannot choose two disjoint pairs of indices with each pair corresponding to different eigenvalues as in Section~\ref{sm:sec:8}.
Write $\rho=\lambda I+\delta\proj{\psi}$, and in the Schmidt basis take
$\psi=\sum_i s_i|ii\rangle$. For almost all $\psi$, we have $s_i>0$,
and the products $s_i s_j$ with $i\le j$ are pairwise distinct.
Indeed, taking $s_i\propto2^{-2^i}$ and normalizing,
the discriminant of the partial transpose of $\proj{\psi}$ is nonzero.

If $\lambda=0$, then $\rho$ is a pure state and hence minimal.
If $\delta<0$, positivity implies $|\delta|\le\lambda$.
At this point, the difference between $\rho/\lambda$ and $I$ is a Hermitian matrix
whose Hilbert--Schmidt norm is at most one; by the Gurvits--Barnum ball~\cite{sm:GB},
$\rho$ is separable.

In the following consider the case $\lambda,\delta>0$. Assume that $\rho$ is entangled and not minimal.
From the form of the product Kraus operators producing an entangled state $x$,
a representative state of this type can be written as
$E\otimes F+|y\rangle\langle y|$,
where $E,F$ are positive definite on their respective local support spaces.
We now prove that, within the same type, the squared moduli of the two local factors of any nonzero overlap
are scalar operators.
By Eq.~\eqref{sm:eq:2}, it suffices to rule out the case where $P,Q$ are both singular.
Let $U=\ran P$ and $V=\ran Q$. Then $U\otimes V$ is a
reducing subspace of $x$, and $U\otimes\bar V$ is a
reducing subspace of $x^\Gamma$. In a basis adapted to the above subspace decomposition,
take $e_i\in U$, $e_k\in U^\perp$, $e_j\in V$, and $e_l\in V^\perp$.
Write $\alpha=y_{ij}$, $\beta=y_{il}$, and $\gamma=y_{kj}$; then
\[
 E_{ii}F_{jl}+\alpha\bar\beta=0,\quad
 E_{ik}F_{jj}+\alpha\bar\gamma=0,\quad
 E_{ik}F_{lj}+\beta\bar\gamma=0 .
\]
The third equality uses partial transposition. Substituting
$F_{lj}=-\bar\alpha\beta/E_{ii}$ and
$E_{ik}=-\alpha\bar\gamma/F_{jj}$ into the third equality gives
$(1+|\alpha|^2/(E_{ii}F_{jj}))\beta\bar\gamma=0$.
If both off-diagonal blocks of $E,F$ are nonzero, one can choose $i,k$ and $j,l$, respectively,
so that $E_{ik}$ and $F_{jl}$ are simultaneously nonzero. Then the first two equalities give
$\alpha\beta\gamma\ne0$, contradicting the above equation.

By symmetry, assume that $F$ is block diagonal. If $y$ has a nonzero component on $U\otimes V$,
then, since the matrix elements between this subspace and the entire complementary space on Bob's side all vanish,
the support space of $y$ on Bob's side must be contained in $V$.
Otherwise, the second equality implies that $E$ is also block diagonal. In this case, the third equality implies that,
regardless of how these four indices are chosen, we have $\beta\bar\gamma=0$.
Therefore, at least one of the two cross blocks of $y$ is zero.
If the component on $U^\perp\otimes V$ is zero, then the support space of $y$ on Bob's side
is contained in $V^\perp$. If the component on $U\otimes V^\perp$ is zero,
then the support space of $y$ on Alice's side is contained in $U^\perp$.
In either case, there exists a nontrivial local projection commuting with $x$,
contradicting local irreducibility.

\subsection{The exceptional eigenvector fixes its product subspace}\label{sm:sec:12a}
Consider the compression $V_j^\dagger\rho V_j$ of $\rho$ onto some entangled copy.
By Eq.~\eqref{sm:eq:1} and the modulus properties of the overlap obtained above,
every nonzero term after compression is a positive multiple of $x$.
Let $\gamma_j=\Tr(V_j^\dagger\rho V_j)>0$; then
\[
        \gamma_j x=\lambda I+\delta|V_j^\dagger\psi\rangle
                                    \langle V_j^\dagger\psi| .
\]
These projected vectors are all nonzero and span the same eigenline
$\CC\phi$ corresponding to the largest eigenvalue of $x$. By local irreducibility, the unit vector $\phi$
has full support on both sides, and hence its rectangle has dimension
$a\times a$, where $a\ge2$.

Using the notation of Section~\ref{sm:sec:3}, let $H$ be the weighted sum of the projections onto the rectangles of this type,
$W=\ran H$, and $T=\rho^\Gamma$.
Since $[\rho,H]=0$, $\psi$ is an eigenvector of $H$,
and since all the above projections are nonzero, the corresponding eigenvalue is positive.
Also, since the spectrum of $T$ is nondegenerate and $H^\Gamma$ commutes with $T$,
$H^\Gamma$ is diagonal in the basis $|ii\rangle,(|ij\rangle\pm|ji\rangle)/\sqrt2$.
Taking partial transposition once more shows that
$H$ leaves the diagonal subspace and each one-dimensional subspace spanned by an off-diagonal basis vector invariant.
$H^+\rho$ has this same property.

Since the embedded eigenbases span $W$, while $H^+\rho$ vanishes on $W^\perp$,
its eigenspace corresponding to the largest eigenvalue is spanned by the vectors $V_j\phi$.
The vector $\psi$ belongs to $W$ and is orthogonal to all embedded eigenvectors corresponding to smaller eigenvalues,
so it also belongs to this subspace. This subspace contains no nonzero product vector.
Indeed, if it contained a product vector, then under each $V_j^\dagger$,
its image would both belong to the entangled eigenline $\CC\phi$ and be either a product vector or the zero vector;
hence it would have to be zero. Thus this vector would be orthogonal to $W$, contradicting that it is a nonzero vector in $W$.
Since all off-diagonal basis vectors are product eigenvectors,
the eigenspace corresponding to the largest eigenvalue must be contained in the diagonal subspace.

Therefore, each $V_j\phi$ involves exactly $a$ coordinate indices that are the same on both sides,
and these indices uniquely determine the corresponding rectangle.
Different index sets must be disjoint; otherwise partial overlap would make the corresponding overlap nonzero,
while its squared modulus would not be a scalar operator.
Each rectangle is orthogonal to all other noncoinciding rectangles,
and hence is a reducing subspace of $\rho$.
Since the projection of $\psi$ onto every such rectangle is nonzero,
and the exceptional eigenvalue is nondegenerate, its corresponding eigenline must be contained in this rectangle.
Since $\psi$ has full Schmidt rank, this rectangle cannot be a proper subspace,
and Section~\ref{sm:sec:2} has already ruled out the possibility that it fills the entire space.
This proves Lemma~S6.\proofend

\section{Reversible targets for the two sectors}\label{sm:sec:decode}
\smclaim{Theorem S1 (Fixed spectrum)}
Fix the spectrum of the input state. Under the Haar measure, for almost all eigenbases for which $\rho$ is entangled,
the following classification holds. If $q\ge p$, then all reversible target states are LU equivalent to $\rho$.
If $q<p$, use the decomposition in Section~\ref{sm:sec:14}.
When $r<p$, all reversible target states are exactly the states in Eq.~\eqref{sm:eq:7}.
When $q<p\le r$, all reversible target states are exactly the states in Eq.~\eqref{sm:eq:8},
where $\sigma_1$ is given by Eq.~\eqref{sm:eq:7}, $\ell b<n$,
and $\zeta$ may be any separable state on the corresponding complementary space.
The two thresholds in Eq.~\eqref{eq:criteria} of the main text are
\[
 \OO_{\LU}(\rho)\subsetneq\QQ(\rho)\ \Longleftrightarrow\ 2mr\le n,
 \qquad
 \QQ(\rho)\subsetneq\RR(\rho)\ \Longleftrightarrow\ ms<n .
\]

\tc{Proof.}
When $q\ge p$, the classification of ordinary reversible conversions follows from Lemmas~S4 and~S6 and the results of Section~\ref{sm:sec:2}. Below we discuss the case $q<p$;
the proof concerning purification recovery is deferred to Section~\ref{sm:sec:both}.

\subsection{Decoding after embedding into a larger space}\label{sm:sec:13}

Let $\tau$ be minimal on its $m\times b$ rectangle,
and let the dimension of Bob's space be $n\ge b$.
After the reverse operation, Bob can project the output onto the subspace originally occupied by $\tau$
and replace any state lying in the complementary space by some fixed state in that subspace.
This does not affect the result of the return.
Write the two channels in product Kraus representations; by minimality,
the final output of every positive-probability path is $\tau$.
Therefore, both inequalities in Eq.~\eqref{sm:eq:localmean} are equalities at every step.
The intermediate state of each positive-probability branch is $V_j\tau V_j^\dagger$,
where $V_j$ is the tensor product of a unitary on Alice's side and an isometry on Bob's side.
The compressed reverse Kraus operators satisfy
$R_iV_j=\alpha_{ij}L_{ij}$,
where $L_{ij}$ is a product unitary leaving $\tau$ invariant,
and $\alpha_{ij}$ may be zero. Since all copies share the same decoder,
from $\sum_i R_i^\dagger R_i=I$ we obtain
\[
 V_j^\dagger V_k=\sum_i\bar\alpha_{ij}\alpha_{ik}L_{ij}^\dagger L_{ik}.
\]
This is the overlap relation in Eq.~\eqref{sm:eq:1}.
As in Section~\ref{sm:sec:2}, conjugating Bob's factors preserves completeness,
so the conjugated overlap commutes with $\tau^\Gamma$ and Eq.~\eqref{sm:eq:2} applies.
Following the orthogonalization argument in Section~\ref{sm:sec:5},
we obtain the set of all reversible target states
\begin{equation}
 \left\{\sum_{j=1}^{\ell}w_j(U_j\otimes W_j)\tau(U_j\otimes W_j)^\dagger
       \;\bigg|\;W_i^\dagger W_j=\delta_{ij}I_b,\ U_j\in U(m),\
        \ell b\le n\right\},
 \label{sm:eq:7}
\end{equation}
where $w_j>0$ and $\sum_jw_j=1$.
In this orthogonal representation, $V_j=U_j\otimes W_j$.
Bob samples $j$ with probability $w_j$ on encoding and reads it on decoding.
He sends $j$ to Alice at each step so they can apply $V_j$ and its inverse
on the corresponding range.

\subsection{One compression for both thresholds}\label{sm:sec:14}
Assume $q<p$. Since $h=D-q>D/2$, the eigenvalue $\lambda$ of multiplicity $h$ is unique.
If $r<p$, then the multiplicity $D-r$ of the zero eigenvalue is greater than $D/2$,
so $\lambda=0$ and $q=r$. If $r\ge p$, then the multiplicity of the zero eigenvalue
is at most $D-p<h$, so $\lambda>0$.
Since $\rho$ is entangled, the case $q=0$ can be excluded.
In the given order, take an orthonormal set of eigenvectors
$\psi_1,\ldots,\psi_q$ corresponding to the remaining eigenvalues. To determine on which degrees of freedom on Bob's side
$\rho$ differs from $\lambda I$, write
\[
  \psi_k=\sum_{a=1}^m |a\rangle\otimes y_{ak},\qquad
  \mathcal B=\operatorname{span}\{y_{ak}\}_{a,k}.
\]
Almost surely, $b=\dim\mathcal B=mq<n$.
Indeed, before orthonormalization, take a Gaussian frame;
its $mq$ slices are mutually independent Gaussian vectors,
and an invertible frame transformation does not change the rank of this set of vectors.
With respect to the decomposition $\mathcal B\oplus\mathcal B^\perp$ on Bob's side, we have
\[
 \rho=t\tau\oplus(1-t)\eta,\qquad
 t=1-m(n-b)\lambda,\qquad \eta=\frac{I_{m(n-b)}}{m(n-b)} .
\]
Since projection onto $\mathcal B$ is a local operation, $\rho$ is entangled if and only if
$\tau$ is entangled. When $\lambda=0$, the weight of the second term is zero.
On $\CC^m\otimes\mathcal B$, the normalized state $\tau$
has $q$ exceptional eigenvalues counted with multiplicity, and all remaining eigenvalues are $\lambda/t$,
with multiplicity $mb-q=(m^2-1)q>q$. Therefore, the parameters corresponding to $\tau$ are
\begin{equation}
 D'=m^2q,\qquad p'=\left\lceil\frac{b}{m}\right\rceil=q,\qquad
 q'=D'-(m^2-1)q=q.
 \label{sm:eq:boundary}
\end{equation}
The compressed state $\tau$ lies exactly in the boundary case $q'=p'$ of Lemma~S6.

When applying this lemma, one must also take into account the dependence of $\mathcal B$ on the eigenvectors.
On the full-measure set where the slices are linearly independent, take $y_{ak}$ as columns
to form a matrix $Y\in\CC^{n\times mq}$; then the projection onto $\mathcal B$ is
$P_{\mathcal B}=Y(Y^\dagger Y)^{-1}Y^\dagger$.
On a local chart of the Grassmannian, choose for $\mathcal B$ an orthonormal frame $W$
that varies smoothly with $\mathcal B$.
Let $\mathrm{St}(N,q)$ denote the space of all orthonormal $q$-frames in $\CC^N$.
Consider the map
\[
 (\psi_k)_k\longmapsto(\mathcal B,\Phi),\qquad
 \Phi_k=(I_m\otimes W^\dagger)\psi_k .
\]
When $\Phi$ ranges over the open subset of $\mathrm{St}(mb,q)$ consisting of frames whose slices are linearly independent,
this map has a smooth inverse $\psi_k=(I_m\otimes W)\Phi_k$.
Since $b=mq$, we have $2b(n-b)+2mbq-q^2=2mnq-q^2$,
so the real dimensions on the two sides of the map are equal.
Therefore, in these coordinates, the original frame measure is absolutely continuous with respect to
the product of the Grassmannian volume measure and the frame volume measure.

In the coordinates given by $W$, since the compressed state is the scalar operator $(\lambda/t)I$
on the remaining eigenspaces, $\Phi$ completely determines the compressed state.
Let $E$ be the set of frames satisfying either of the following conditions:
at least one marginal of the compressed state is not full-rank, or the compressed state, though entangled, is not minimal.
By the rank condition, the openness of the set of entangled states, and the measurability proved in Section~\ref{sm:sec:2},
$E$ is a measurable set. Let $\pi$ select from a unitary matrix in $U(mb)$
the columns corresponding to the $q$ exceptional eigenvalues. The pushforward of the Haar measure under $\pi$
is exactly the normalized frame volume measure.
For a given spectrum of $\tau$, Lemmas~S4 and~S6 imply that
$\pi^{-1}(E)$ has Haar measure zero, and hence
\[
 \mu_{\mathrm{St}(mb,q)}(E)=\mu_{U(mb)}\bigl(\pi^{-1}(E)\bigr)=0 .
\]
By absolute continuity and Fubini's theorem, on each local chart,
the original frames satisfying $\Phi\in E$ form a null set.
Taking countably many such charts to cover the entire parameter space, the resulting set is still a null set.
Therefore, for almost all eigenbases for which $\rho$ is entangled,
both marginals of $\tau$ are full-rank, and $\tau$ is minimal on
$\CC^m\otimes\mathcal B$.

If $\lambda=0$, one can directly apply Eq.~\eqref{sm:eq:7}.
The rank of the target state is $\ell r$. When $\ell=1$,
the corresponding embedding can be extended to an LU operation.
Only when $n\ge2mr$ can one take $\ell=2$.
For $U_1=U_2=I_m$, Alice needs to do nothing to her system,
and Bob alone can complete this conversion without communication between the two parties.

\subsection{Separating the two sectors in a return}\label{sm:sec:noflow}
\smclaim{Lemma S7 (No transfer between sectors)}
Let $\rho=t\tau\oplus(1-t)\eta$, $0<t<1$,
where $\tau$ is an entangled minimal state on $\CC^m\otimes\mathcal B$,
both local support spaces are full-dimensional, and $\eta$ is
a separable state on $\CC^m\otimes\mathcal B^\perp$.
If two SEP channels $F$ and $R$ satisfy $RF(\rho)=\rho$,
then $RF(\tau)=\tau$ and $RF(\eta)=\eta$.
The support spaces of $F(\tau)$ and $F(\eta)$ on Bob's side are mutually orthogonal.
Given the above decomposition of $\rho$ and the target state $\sigma=F(\rho)$,
the outputs of both sectors are independent of the choice of SEP encoder.

\tc{Proof.}
Pad the states on the two sectors with zeros on their respective complementary spaces to extend them to the whole system.
Let $P_1=I_m\otimes P_{\mathcal B}$, $P_2=I-P_1$,
and write $T_i(X)=P_i R(F(X))P_i$. From the two diagonal blocks we obtain, respectively,
\begin{align}
 tT_1(\tau)+(1-t)T_1(\eta)&=t\tau,\\
 tT_2(\tau)+(1-t)T_2(\eta)&=(1-t)\eta.
\end{align}
Taking traces gives $t\Tr T_2(\tau)=(1-t)\Tr T_1(\eta)$.
Assume that both are positive. On the first sector, consider the map
\[
 Y\longmapsto T_1(Y)+\Tr[T_2(Y)]\frac{T_1(\eta)}{\Tr T_1(\eta)}.
\]
By the first diagonal-block equality, this trace-preserving map leaves $\tau$ invariant.
The second term prepares a separable state. Since the Kraus operators of $T_2$ are all product operators,
the effect corresponding to this term can be written as a sum of positive semidefinite product operators.
Decomposing this effect and the prepared state into rank-one product terms,
one obtains a separable return for $\tau$
in which some positive-probability branch outputs a pure product state.
By minimality, the outputs of these branches should all equal $\tau$,
but $\tau$ is entangled, a contradiction.
Therefore, both traces above are zero. By positivity, the off-diagonal blocks are also zero.
Hence $RF$ leaves $\tau$ and $\eta$ invariant separately.

Let $\sigma_1=F(\tau)$ and $\zeta=F(\eta)$.
By the argument in Section~\ref{sm:sec:13} about a common decoder,
$\sigma_1$ has the form in Eq.~\eqref{sm:eq:7},
where $V_j=U_j\otimes W_j$. Moreover, $\zeta$ is a separable state.
When encoding $\tau$, select $j$ with probability $w_j$ and apply $V_j$.
Then apply $R$, let Bob measure to distinguish the two sectors,
and reset any state lying in the second sector to some fixed product state in the first sector.
Since $R(\sigma_1)=\tau$, the above operation constitutes
a separable return for $\tau$ on the smaller system.
The probability of measuring the second sector is zero. By the equality condition in Section~\ref{sm:sec:1},
the operators corresponding to all paths passing through this sector vanish on the entire input rectangle.
Summing the effects of the reset operation gives
$P_2R_iV_j=0$ for every reverse Kraus operator $R_i$ and every $j$.

Let $R^*$ be the adjoint map of $R$, defined by
$\Tr[R^*(Y)X]=\Tr[Y R(X)]$.
Then the effect $M=R^*(P_2)$ vanishes on the rectangle of every copy.
On the other hand, from $\Tr(M\zeta)=1$ and $0\le M\le I$,
$M$ acts as the identity map on $\supp\zeta$.
Since the support space of every copy on Alice's side is the entire local space,
the support spaces of the outputs of the two sectors on Bob's side must be mutually orthogonal, and hence
\begin{equation}
 \sigma=t\sigma_1+(1-t)\zeta,\qquad
 \supp\zeta\subseteq\CC^m\otimes
                  \left(\sum_j\ran W_j\right)^\perp .
 \label{sm:eq:8}
\end{equation}
Fix a SEP return channel $R$ from $\sigma$ to $\rho$.
For every SEP encoder $F$ taking $\rho$ to $\sigma$, we have
\[
 M\sigma=(1-t)F(\eta),\qquad (I-M)\sigma=tF(\tau).
\]
Thus $\sigma$ fixes both $\zeta=F(\eta)$ and $\sigma_1=F(\tau)$.\proofend

\subsection{Converse, isospectral targets, and the fixed-rank measure}\label{sm:sec:15}
Conversely, when $\ell b<n$, Bob first distinguishes the two sectors
and operates on each copy by the method of Section~\ref{sm:sec:13}.
On the complementary space, during encoding the two parties can use a finite product ensemble
to prepare an arbitrary separable state $\zeta$, and during decoding they re-prepare $\eta$.
Each conversion requires only one message from Bob to Alice,
informing her of the sector and the required label.
Since one-way LOCC from Bob to Alice is contained in LOCC, and LOCC is contained in
SEP~\cite{sm:LOCC}, the sets of reversible target states under the three classes of operations are exactly the same.

Keep only one copy and replace $\eta$ by a full-rank product state,
so that Alice's marginal state has a nonuniform spectrum while Bob's marginal state remains maximally mixed.
This strictly increases the purity while keeping the rank unchanged.
Therefore, in this case there always exists a reversible target state outside the LU orbit.
If the target state and the input state have the same spectrum, then each copy contributes an eigenvalue
$w_j\lambda$ with multiplicity at least $(m^2-1)q>q$.
In the input state, only $\lambda$ has such a high multiplicity, so every $w_j$ must equal one.
Hence there can be only one copy, whose spectrum is the same as that of the first block of the input state,
and all eigenvalues on the entire complementary rectangle are $\lambda$.
Therefore, $\zeta$ must be the maximally mixed state on this space, and the target state is LU equivalent to the input state.
For $r<p$, equality of ranks already gives LU equivalence by Section~\ref{sm:sec:14}.

\tc{Fixed rank.}
By the discriminant of the nonzero spectrum, the set of states with degenerate positive eigenvalues has measure zero.
Hence almost everywhere $q=\min(r,D-1)$.
When $r\ge p$, by the results of Section~\ref{sm:sec:2} and the openness of the set of entangled states,
the entangled states satisfying $v<f$ form a measurable set.
In the spectral coordinates ordered by eigenvalue, the induced Hilbert--Schmidt volume measure
has a smooth density that is everywhere positive with respect to the product of the volume measure on the eigenvalue space
and the volume measure on the flag manifold.
Therefore, the conclusions on each spectral orbit together with Fubini's theorem yield the fixed-rank conclusions.

When $r<p$, on the full-measure set in Section~\ref{sm:sec:14} where the slices are linearly independent,
for any set of pairwise distinct positive eigenvalues,
the same set of frame local charts can be used.
On these charts, the compressed state varies continuously with the frame and the eigenvalues.
By the same compactness argument, on the fixed compressed space,
the states that fail to be minimal form a measurable set.
For each given spectrum, by Section~\ref{sm:sec:14},
among the frames for which the input state is entangled, those for which the compressed state fails to be minimal
form a set of measure zero. Hence Fubini's theorem applies here as well.

In summary, at fixed rank, for almost all entangled input states,
a reversible target state outside the LU orbit exists if and only if $2mr\le n$.

\section{Recovery of the input purification}\label{sm:sec:ref}
\subsection{What is recovered}\label{sm:sec:refdefs}

Let $\ket{\Psi_\rho}$ be a purification of $\rho$ on $ABZ$,
and let $\mathcal N$ be a channel acting on $AB$.
Following Schumacher's convention~\cite{sm:Schumacher} for entanglement fidelity, we have
\begin{equation}
 F_e(\rho,\mathcal N)
 =\langle\Psi_\rho|(\mathcal N\otimes\mathrm{id}_Z)(\proj{\Psi_\rho})|\Psi_\rho\rangle
 =\sum_i |\Tr(\rho N_i)|^2 ,
 \label{sm:eq:fe}
\end{equation}
where $\{N_i\}$ is any set of Kraus operators for $\mathcal N$.
Computing the amplitude of each branch on the purification one by one yields the trace formula above.

Let $C=\supp\rho$ and $\mathcal S=\mathcal S(\rho)=\mathcal A_\rho\otimes\mathcal B_\rho$,
where $\mathcal A_\rho=\supp\rho_A$ and $\mathcal B_\rho=\supp\rho_B$
have dimensions $a_\rho$ and $b_\rho$, respectively. The following three conditions are equivalent.
\begin{enumerate}
\item $F_e(\rho,\mathcal N)=1$.
\item In any Kraus representation, for every $i$ we have
$N_i|_C=c_i I|_C$, and $\sum_i|c_i|^2=1$.
\item For every operator $X$ supported on $C$, we have $\mathcal N(X)=X$.
\end{enumerate}
Indeed, for the weighted average of the pure-state branches to equal $\proj{\Psi_\rho}$,
the state vector of every positive-probability branch must be proportional to $|\Psi_\rho\rangle$.
Performing the Schmidt expansion with respect to $AB|Z$ yields the second condition,
including branches of zero norm.
Conversely, it suffices to examine the action of $\mathcal N$ on the matrix units and then use linearity.
This is exactly the exact code recovery condition for a composite channel on $C$~\cite{sm:KL}.
Since any extension of $\rho$ can be prepared from its purification
by applying a channel to $Z$, all such extensions can also be recovered.

If $F_e(\rho,RF)=1$, then appending after $R$ a channel that maps every output into $C$
while leaving all states on $C$ unchanged gives a left inverse of $F|_C$.
By the result of Nayak and Sen~\cite{sm:NS}, on $C$ we have
$F(X)=V(X\otimes\xi)V^\dagger$,
where $V$ is an isometry and $\xi$ is a fixed state. Therefore
$\operatorname{rank}F(\rho)=\operatorname{rank}\rho\,\operatorname{rank}\xi$.
If encoding increases the rank, then the purification of the output state cannot be recovered via $\rho$.

\subsection{A local rank criterion for every input}\label{sm:sec:allref}

\smclaim{Theorem S2 (Purification recovery for arbitrary inputs)}
For an arbitrary bipartite state $\rho$, we have
\begin{equation}
 \QQ_{\SEP}(\rho)=\OO_{\LU}(\rho)
 \quad\Longleftrightarrow\quad
 2a_\rho>m\ \text{and}\ 2b_\rho>n .
 \label{sm:eq:anyref}
\end{equation}
This equivalence also holds for LOCC and for one-way LOCC with either specified communication direction.

\tc{Proof.}
Suppose $2a_\rho\le m$ or $2b_\rho\le n$.
The party satisfying this condition can choose, on the support space of its marginal state, two isometries whose image spaces are mutually orthogonal, and apply one of them with equal probability.
Applying such an operation to the Bell pair in a $4\times2$ system
yields the example in~\cite{sm:deVicente}.
The rank of the resulting intermediate state is twice that of $\rho$.
By distinguishing the two image spaces and then applying the corresponding inverse map,
that party can recover any operator on $\mathcal S$, without any communication during the whole process.

Conversely, let two SEP channels satisfy $F_e(\rho,RF)=1$,
with product Kraus operators $F_i$ and $R_j$, respectively.
Every positive-probability branch of the composite channel restores $\rho$ to its original state.
By the argument in Section~\ref{sm:sec:1} for two-step operations,
both inequalities in Eq.~\eqref{sm:eq:localmean} are equalities at every step.
On $\mathcal S$, the positive-probability branches can be written as $F_i=\sqrt{p_i}V_i$,
where $V_i$ are product isometries and $p_i>0$.
The zero-probability branches vanish on all of $\mathcal S$.
Let $\iota$ be the natural embedding of $\mathcal S$ into the whole system space.
For each $i$ with $p_i>0$ and every $j$, we have
\begin{equation}
 R_j V_i=\alpha_{ji}\,\iota L_{ji},\qquad
 L_{ji}=L_{ji}^A\otimes L_{ji}^B,\qquad L_{ji}|_C=I|_C ,
 \label{sm:eq:codebranch}
\end{equation}
where $L_{ji}$ is a unitary on $\mathcal S$.
Indeed, for every positive-probability branch, $R_jV_i$ is a scalar multiple of some product isometry,
and its image space is exactly $\mathcal S$.
By the result of Section~\ref{sm:sec:refdefs}, the phases can be chosen appropriately
so that $L_{ji}$ acts as the identity map on $C$.
If $R_jV_i=0$, take $\alpha_{ji}=0$ and $L_{ji}=I$.

For $V_i=V_i^A\otimes V_i^B$ and $V_k=V_k^A\otimes V_k^B$,
define the local overlaps on the two sides as
$A=(V_i^A)^\dagger V_k^A$ and $B=(V_i^B)^\dagger V_k^B$.
By completeness,
\begin{equation}
 \Xi_{ik}=V_i^\dagger V_k=A\otimes B
   =\sum_j\bar\alpha_{ji}\alpha_{jk}L_{ji}^\dagger L_{jk}.
 \label{sm:eq:coverlap}
\end{equation}
Therefore, $\Xi_{ik}$ and $\Xi_{ik}^\dagger$ are scalar operators on $C$,
with corresponding scalars $z$ and $\bar z$.
Let $P=A^\dagger A$ and $Q=B^\dagger B$.
For arbitrary $y,y'\in C$, we have
\begin{equation}
 (P\otimes Q)y=|z|^2 y,\qquad
 [P\otimes\bar Q,(|y\rangle\langle y'|)^\Gamma]=0 .
 \label{sm:eq:twooverlap}
\end{equation}
To prove the second equality, take the complex conjugate of the Bob-side factor in all reverse Kraus operators;
completeness still holds.
Applying the same operation to each product equality in Eq.~\eqref{sm:eq:codebranch},
the phases of the scalar factors may change.
Since $L_{ji}$ leaves $y$ and $y'$ invariant,
each $L_{ji}^A\otimes\overline{L_{ji}^B}$ commutes with
$(|y\rangle\langle y'|)^\Gamma$.
Therefore, the conjugated overlap $A\otimes\bar B$ and its adjoint
also commute with all such operators.

Choose eigenbases of $P$ and $Q$, and denote the corresponding eigenvalues by $\xi_u$ and $\eta_v$.
If there exists $y\in C$ such that $y_{uv}\ne0$, we call the position $(u,v)$ occupied.
By the definitions of $\mathcal A_\rho$ and $\mathcal B_\rho$,
every row and every column contains at least one occupied position.
For arbitrary two occupied positions $(u,v)$ and $(s,t)$,
choose $y,y'\in C$ such that $y_{uv}\ne0$ and $y'_{st}\ne0$, respectively.
Using the first equality in Eq.~\eqref{sm:eq:twooverlap},
and then examining the $(ut,sv)$ matrix element of the second equality.
In the second equality, the conjugate basis is used on Bob's side,
so this matrix element of $(|y\rangle\langle y'|)^\Gamma$ is
$y_{uv}\overline{y'_{st}}$. Thus
\begin{equation}
 \xi_u\eta_v=\xi_s\eta_t=|z|^2,\qquad
 \xi_u\eta_t=\xi_s\eta_v .
 \label{sm:eq:cells}
\end{equation}
For any $u,t$, one can always find two occupied positions $(u,v)$ and $(s,t)$,
and hence
\[
 (\xi_u\eta_t)^2=(\xi_u\eta_t)(\xi_s\eta_v)
 =(\xi_u\eta_v)(\xi_s\eta_t)=|z|^4 .
\]
Since $\xi_u,\eta_t\ge0$, we have $P\otimes Q=|z|^2 I_{\mathcal S}$.

Now assume $2a_\rho>m$ and $2b_\rho>n$.
Then the two image spaces on Alice's side must have nontrivial intersection,
and the same holds on Bob's side. Therefore
$\|P\|_\infty=\|Q\|_\infty=1$, and hence $|z|=1$.
Thus, for every $y\in C$, we have $V_k y=zV_i y$.
This shows that all positive-probability branches of the forward conversion yield exactly the same output state.
Moreover, a single product isometry on $\mathcal S$
can be extended on the two sides to unitaries, so Eq.~\eqref{sm:eq:anyref} holds.\proofend

\subsection{The two sets at a prescribed spectrum}\label{sm:sec:both}
\tc{Final step in the proof of Theorem~S1.}
Fix the spectrum of the input state. By the counting of the local components of the eigenvectors in Section~\ref{sm:sec:14},
for almost all eigenbases we have $a_\rho=m$ and $b_\rho=\min(n,mr)$.
When $r<p$, the space $\mathcal B$ spanned by the components on Bob's side of the $q$ exceptional eigenvectors
is exactly $\mathcal B_\rho$, so $b=b_\rho=mr$.
When $ms<n$, we have $b=ms<n$, while $\mathcal B_\rho=\CC^n$.
Therefore, when $r\ge p$, both marginals are almost surely full-rank,
and Eq.~\eqref{sm:eq:anyref} immediately gives
$\QQ_{\SEP}(\rho)=\OO_{\LU}(\rho)$.

For $r<p$, the protocol of Section~\ref{sm:sec:13} realizes every target in
Eq.~\eqref{sm:eq:7}. Its composite Kraus operators on $\mathcal S$ are
$V_i^\dagger\sqrt{w_j}V_j=\delta_{ij}\sqrt{w_j}I_{\mathcal S}$,
so the protocol recovers every operator on $\mathcal S$, hence on $C$.
Writing $B\to A$ for one-way LOCC from Bob to Alice, we obtain for each
fixed spectrum and almost all entangled inputs
\begin{equation}
 \QQ_{B\to A}(\rho)=\QQ_{\LOCC}(\rho)
 =\QQ_{\SEP}(\rho)=
 \begin{cases}
 \RR_{\SEP}(\rho),&r<p,\\
 \OO_{\LU}(\rho),&r\ge p .
 \end{cases}
 \label{sm:eq:qsets}
\end{equation}
When $r<p$, Bob's space can accommodate two mutually orthogonal image spaces
if and only if $2mr\le n$.
When $r\ge p$, the input state contains a separable sector if and only if $ms<n$.
This proves the two strict inclusion relations in Theorem~S1.\proofend

\section{Optimal recovery and information loss}\label{sm:sec:gap}
In the following, let $R$ denote a return channel satisfying $R(\sigma)=\rho$, and let $G$ denote an arbitrary joint decoder acting on $AB$. Except in Section~\ref{sm:sec:approx}, the forward conversion is required to be exact.

\subsection{A fidelity bound for a prescribed intermediate state}\label{sm:sec:bound}

Fix a pair of states satisfying $\sigma\in\RR_{\SEP}(\rho)$, and consider
\begin{equation}
 \mathfrak F(\rho\to\sigma)=
 \max_{\substack{F\in\SEP,\ F(\rho)=\sigma\\
                  G\ {\rm a\ channel\ on}\ AB}}
 F_e(\rho,GF).
 \label{sm:eq:opt}
\end{equation}
Since the sets of Choi matrices corresponding to the two classes of channels are both compact, the above maximum is attained.

As in Lemma~S7, let $\rho=t\tau\oplus(1-t)\eta$, $0<t<1$,
where $\tau$ is an entangled minimal state on $\CC^m\otimes\mathcal B$,
both local support spaces are full-dimensional, and $b=\dim\mathcal B$.
On the complementary space, take $\eta=I_{d_0}/d_0$, where $d_0=m(n-b)$.

By Lemma~S7, once the target state is given, all admissible $F$
map $\eta$ to the same state $\zeta$.
If $F(\tau)$ consists of $\ell$ mutually orthogonal copies,
then Eq.~\eqref{sm:eq:8} gives
$d=\operatorname{rank}\zeta\le m(n-\ell b)\le d_0$.

Let the positive eigenvalues of $\zeta$ be $\zeta_1,\ldots,\zeta_d$.
For any joint decoder, we have
\begin{equation}
 \sqrt{F_e(\rho,GF)}\le t+(1-t)B(\zeta),\qquad
 B(\zeta)=\frac{1}{d_0}\sum_{u=1}^{d}\min\{1,\sqrt{d_0\zeta_u}\}.
 \label{sm:eq:loss}
\end{equation}
Since $B(\zeta)\le d/d_0$, under the convention using $\sqrt{F_e}$,
the fidelity upper bound for the second sector includes the unassisted compression bound
given by Farber and Gour~\cite{sm:FG} in Theorem~5.
After further specifying the intermediate state $\zeta=F(\eta)$, even when $d=d_0$,
a tighter upper bound may still be obtained.

Apply the triangle inequality to the vector formed by the branch amplitudes in Eq.~\eqref{sm:eq:fe}.
Since the contribution of $\tau$ is at most $t$, it suffices to estimate $\sqrt{F_e(\eta,GF)}$.
By positivity, the restriction of every forward Kraus operator to the second sector
has range contained in $\supp\zeta$.
Denote these restrictions by $C_i:\CC^{d_0}\to\CC^d$,
and project the outputs of the decoder's Kraus operators back onto the second sector,
obtaining $D_j:\CC^d\to\CC^{d_0}$. Thus
$\sum_i C_i^\dagger C_i=I_{d_0}$,
$\sum_i C_i C_i^\dagger=d_0\zeta$, and
$\sum_j D_j^\dagger D_j\le I_d$.
In the eigenbasis of $\zeta$, construct a matrix $R_u$ whose $i$-th row is $\langle u|C_i$,
and a matrix $S_u$ whose $j$-th column is $D_j|u\rangle$.
Denote the Hilbert--Schmidt norm and the operator norm by
$\|\cdot\|_2$ and $\|\cdot\|_\infty$, respectively. Then
\begin{equation}
 d_0\sqrt{F_e(\eta,GF)}
 =\left\|\sum_u R_u S_u\right\|_2
 \le\sum_u\|R_u\|_\infty\|S_u\|_2
 \le\sum_u\min\{1,\sqrt{d_0\zeta_u}\}.
 \label{sm:eq:compression}
\end{equation}
The last inequality uses
$R_u^\dagger R_u\le I$, $\|R_u\|_2^2=d_0\zeta_u$,
and $\|S_u\|_2\le1$.

Only when $d=d_0$ and all $\zeta_u=1/d_0$
do we have $B(\zeta)=1$. In this case necessarily $\ell=1$,
and the state on the complementary space is the maximally mixed state; hence the target state is LU equivalent to $\rho$.
Combining this with the results of Section~\ref{sm:sec:both},
for any given spectrum and almost all entangled input states, we have
\[
 \{\sigma\in\RR_{\SEP}(\rho):\mathfrak F(\rho\to\sigma)=1\}
 =\QQ_{\SEP}(\rho).
\]

\subsection{Full-rank pairs and the constraint from partial transposition}\label{sm:sec:family}

Take integers $c\ge2$ and $k\ge1$, and let
\[
 L=c^k,\qquad h_0=\frac{L-1}{c-1},\qquad
 n=2(L+h_0)=2(1+c h_0),\qquad
 t=\frac1{k+1},\qquad \gamma=\frac{k}{c h_0}.
\]
Pair Bob's levels two by two and label them starting from zero.
The last $h_0$ pairs of levels at the output form the second sector.
Alice holds one qubit; let $\eta_j=I_{4j}/(4j)$ denote the maximally mixed state on the system formed by Alice's qubit and Bob's $j$ pairs of levels.
Take $u,v>0$ with $u^2+v^2=1$, and let
\[
  |\psi\rangle=u|00\rangle+v|11\rangle,\qquad
  \tau=(1-\gamma)\proj{\psi}+\gamma I_4/4 .
\]
Since $c h_0=c+\cdots+c^k\ge2k$, we have $0<\gamma\le1/2$.
Choose $u,v$ satisfying $(1-\gamma)uv>\gamma/4$;
for example, $(u,v)=(3/5,4/5)$ satisfies this condition.
At this point, the unique negative eigenvalue of $\tau^\Gamma$ is $\gamma/4-(1-\gamma)uv$.
By the partial-transpose criterion for two-qubit systems~\cite{sm:Peres,sm:HHH},
the above strict inequality is exactly the necessary and sufficient condition for $\tau$ to be entangled.
Consider the following two full-rank states, from both of which $\tau$ can be extracted by a local projection:
\begin{equation}
 \rho=t\tau\oplus(1-t)\eta_{c h_0},\qquad
 \sigma=\left(\bigoplus_{j=0}^{L-1}\frac{t}{L}\tau\right)
                \oplus (1-t)\eta_{h_0}.
 \label{sm:eq:family}
\end{equation}
All direct sums are taken with respect to the subspace decomposition on Bob's side.
The example in Eq.~\eqref{eq:example} of the main text corresponds to
$k=1$, $u=3/5$, $v=4/5$, and $c=2$.
Since $t\gamma/4=(1-t)/(4ch_0)$, the input state can be written as
\[
 \rho=\frac{t\gamma}{4}I+t(1-\gamma)\proj{\psi}.
\]
In particular, $s=1$. Conversely, any entangled input state with this spectrum
has the above form in the Schmidt basis of the exceptional eigenvector.
Since the state on the complementary space to the first pair of levels is maximally mixed, $\tau$ must be entangled.
Therefore, every such input state has a corresponding reversible target state in Eq.~\eqref{sm:eq:family}.
As long as $\tau$ is entangled, the exact bounds given in Sections~\ref{sm:sec:sharp}--\ref{sm:sec:global}
are independent of the Schmidt coefficients.

Bob alone can realize bidirectional conversion using the two channels in Eq.~\eqref{sm:eq:optimal}.
Alice's marginal state remains unchanged, and the entropy changes of both $AB$ and $B$ are
$t\log_2 L-(1-t)\log_2 c=0$.
Therefore, the mutual information $I(A{:}B)$ also remains unchanged.

Any SEP encoder $F$ that converts $\rho$ into $\sigma$ must satisfy
\begin{equation}
 F(\tau)=\bigoplus_{j=0}^{L-1} \tau/L,\qquad
 F(\eta_{c h_0})=\eta_{h_0}.
 \label{sm:eq:forced}
\end{equation}
Bob's encoder realizes these outputs. Since $\tau$ is minimal
(Section~\ref{sm:sec:2}), Lemma~S7 fixes them for every SEP encoder.
To bound the environment spectrum in Theorem~S3, we use the negative eigenspace
of the partial transpose~\cite{sm:Song} to constrain each Kraus operator on the input pair.
Let $\chi=(|01\rangle-|10\rangle)/\sqrt2$,
let $P_-$ denote the projection corresponding to $\chi$ on the first pair of levels at the input,
and let $Q_-$ denote the sum of the corresponding projections on the $L$ pairs of levels at the output.
Decompose $X$ as $X=X_+-X_-$,
where $X_+$ and $X_-$ are both positive semidefinite operators with mutually orthogonal supports. Then
\begin{equation}
 (\rho^\Gamma)_-=\nu P_-,\qquad
 (\sigma^\Gamma)_-=\frac{\nu}{L}Q_-,\qquad
 \nu=t[(1-\gamma)uv-\gamma/4]>0.
 \label{sm:eq:minus}
\end{equation}
The negativities~\cite{sm:VW} of the two states, given by
$\Tr[(\rho^\Gamma)_-]$ and $\Tr[(\sigma^\Gamma)_-]$, are both equal to $\nu$.
For an arbitrary SEP encoder that converts $\rho$ into $\sigma$,
take any product Kraus representation $F_i=A_i\otimes B_i$,
and take the complex conjugate of each factor on Bob's side.
The resulting $F_i^\#=A_i\otimes\bar B_i$ form a trace-preserving channel $F^\#$,
which maps $\rho^\Gamma$ to $\sigma^\Gamma$. Therefore
\begin{equation}
 \nu=-\Tr Q_- \sigma^\Gamma
 =\nu\Tr Q_- F^\#(P_-)-\Tr Q_- F^\#((\rho^\Gamma)_+)
 \le \nu\Tr Q_- F^\#(P_-)\le\nu .
 \label{sm:eq:negativeequality}
\end{equation}
It follows that every $F_i^\#\chi$ belongs to $\ran Q_-$.
Any unit vector in this space can be written as
$(I\otimes\sum_{j=0}^{L-1}\beta_j W_j)\chi$,
where $\sum_j|\beta_j|^2=1$,
and $W_j$ embeds one qubit into the $j$-th pair of output levels.
Such a vector has two equal Schmidt coefficients.

Let $E_i=A_i^\dagger A_i$,
and compress $(\bar B_i)^\dagger\bar B_i$ onto the first pair of input levels,
denoting the result by $G_i^{(\chi)}$. Let $p_i=\|F_i^\#\chi\|^2$.
For $F_i^\#\chi$, the determinant of the unnormalized marginal state on Alice's side
equals $p_i^2/4$ on the one hand and
$\det E_i\det G_i^{(\chi)}/4$ on the other. Therefore
\begin{equation}
 p_i=\sqrt{\det E_i\det G_i^{(\chi)}}\le
 \frac{\Tr E_i\Tr G_i^{(\chi)}}{4},\qquad
 \sum_i E_i\otimes G_i^{(\chi)}=I_4 .
 \label{sm:eq:pairdet}
\end{equation}
Both sides sum to one, so each branch attains equality.
As in Lemma~S1, branches of zero probability on $\chi$ vanish on the entire input pair rectangle.
For $p_i>0$, $E_i$ and $G_i^{(\chi)}$ are scalar, $A_i$ is invertible,
and $F_i$ restricts to a scaled product isometry.

When $p_i>0$, denote the label vector of $F_i^\#\chi/\sqrt{p_i}$ by $\beta^{(i)}$.
Since $\chi$ has full Schmidt rank,
if the label is written first, then $\bar B_i$ maps the space spanned by the first pair of input levels
onto all of $\CC\beta^{(i)}\otimes\CC^2$.
Taking the conjugate back and letting $z_i=\overline{\beta^{(i)}}$, we obtain
\[
 F_i|_{\rm pair}=\sqrt{p_i}\ket{z_i}\otimes U_i ,
\]
where $U_i$ is a product unitary operator acting on the two internal qubits.
When $p_i=0$, the unit label vector $z_i$ and the product unitary $U_i$
may be chosen arbitrarily. Taking the partial trace over the two internal qubits in Eq.~\eqref{sm:eq:forced}
gives $\sum_i p_i\proj{z_i}=I_L/L$.

\subsection{Optimal fidelity and forward loss}\label{sm:sec:sharp}

For a purification of $x$, after applying a channel $\mathcal N$ on $AB$,
let $\Delta_Z(x,\mathcal N)$ denote the decrease in mutual information $I(AB{:}Z)$,
measured in bits. Abbreviate $\Delta_Z(\mathcal N)=\Delta_Z(\rho,\mathcal N)$.
Fix a Stinespring isometry $V$ for $\mathcal N$,
and let $\omega_E(x)$ denote the environment state when the input is $x$,
using the notation $S(E)_x=S(\omega_E(x))$ from the main text.
Since the joint output state on $ABZE$ is pure, the mutual-information loss equals exactly the entropic disturbance~\cite{sm:Mac},
\begin{equation}
 \Delta_Z(\mathcal N)=I(E{:}Z)
 =S(\rho)-S(\mathcal N(\rho))+S(\omega_E(\rho)).
 \label{sm:eq:info}
\end{equation}

\smclaim{Corollary S1 (Information loss for a fixed reversible target)}
Let $\rho=t\tau\oplus(1-t)I_{d_0}/d_0$,
where $0<t<1$ and $d_0=m(n-b)$,
$\tau$ is an entangled minimal state on $\CC^m\otimes\mathcal B$,
both local support spaces are full-dimensional, and $\dim\mathcal B=b$.
Fix $\sigma\in\RR_{\SEP}(\rho)$,
and denote by $\zeta$ the normalized state obtained from the remaining part of $\sigma$ in Eq.~\eqref{sm:eq:8}.
Any SEP channel $F$ that converts $\rho$ into $\sigma$ satisfies
\[
 \Delta_Z(F)\ge 2(1-t)\big[\log_2 d_0-S(\zeta)\big].
\]
As long as the target state is not in the LU orbit of $\rho$, the right-hand side is strictly positive.

\tc{Proof.}
Consider an arbitrary channel $F$ with Stinespring isometry $V$,
and take two states $\tau,\eta$ with mutually orthogonal support spaces.
For $\rho=t\tau+(1-t)\eta$, the entropy bounds for mixtures give
\[
 \begin{aligned}
 S(\rho)&=h_2(t)+tS(\tau)+(1-t)S(\eta),\\
 S(F(\rho))&\le h_2(t)+tS(F(\tau))+(1-t)S(F(\eta)),\\
 S(\omega_E(\rho))&\ge tS(\omega_E(\tau))+(1-t)S(\omega_E(\eta)),
 \end{aligned}
\]
where the last inequality comes from concavity of entropy.
Since $\Delta_Z(\tau,F)\ge0$, and by subadditivity of entropy
$S(\eta)=S(V\eta V^\dagger)\le S(F(\eta))+S(\omega_E(\eta))$, we obtain
\[
 \Delta_Z(F)\ge t\Delta_Z(\tau,F)+(1-t)\Delta_Z(\eta,F)
 \ge 2(1-t)\big[S(\eta)-S(F(\eta))\big].
\]
For a given target state, Lemma~S7 gives $F(\eta)=\zeta$.
Taking $\eta=I_{d_0}/d_0$ yields the required lower bound.
Since $\operatorname{rank}\zeta\le m(n-\ell b)\le d_0$,
equality $S(\zeta)=\log_2 d_0$ requires one copy and a maximally mixed
complement, giving LU equivalence as in Section~\ref{sm:sec:bound}.\proofend

For $k=1$ in Eq.~\eqref{sm:eq:family}, this gives the lower bound $\log_2 c$.
For general $k$, we obtain the optimum from the spectrum of the environment state.
Since the input state and the output state have the same joint entropy,
only the last term on the right-hand side of Eq.~\eqref{sm:eq:info} remains.
Let $\pi_a$ denote the uniform probability vector of length $a$,
and let $H$ denote the Shannon entropy in bits.
Use $\lambda(X)$ to denote the vector obtained by arranging the eigenvalues of $X$ in nonincreasing order,
and use $\prec$ to denote majorization, padding vectors with zeros at the end when necessary.

\smclaim{Theorem S3 (Simultaneous optima)}
For every pair of states in Eq.~\eqref{sm:eq:family}, we have
\begin{equation}
 \mathfrak F(\rho\to\sigma)
 =t^2+\frac{(1-t)^2}{c^2}+\frac{2t(1-t)}{\sqrt{Lc}},
 \qquad
 \min_{F\in\SEP:\,F(\rho)=\sigma}\Delta_Z(F)
 =H\big(t\pi_L+(1-t)\pi_c\big).
 \label{sm:eq:amplitudes}
\end{equation}
Bob alone can simultaneously attain these two optimal values and exactly recover $\rho$.

\tc{Proof.}
For a set of product Kraus operators $F_i$ in Section~\ref{sm:sec:family},
construct the label matrix $T$ with $\sqrt{p_i}z_i$ as its $i$-th column.
For any unit vector $\alpha$, the contraction operator $K=\sum_i\alpha_i F_i$ satisfies
\[
 K|_{\rm pair}=(T\otimes I_4)
 \left(\sum_i\alpha_i\ket i\otimes U_i\right),\qquad
 \|K|_{\rm pair}\|_\infty\le L^{-1/2}.
\]
This is because the operator in parentheses is an isometry and $TT^\dagger=I_L/L$.
Therefore $\Tr K\tau K^\dagger\le1/L$.
For the second sector, Eq.~\eqref{sm:eq:forced} and positivity imply that
the image spaces of the restrictions of the various Kraus operators to this sector
are all contained in the same $4h_0$-dimensional subspace. Hence
$\Tr K\eta_{ch_0}K^\dagger\le4h_0/(4ch_0)=1/c$.

The two probabilities above are respectively the expectation values of the corresponding environment states on the vector $\bar\alpha$.
Therefore, for any rank-$a$ projection,
the contributions of the two sectors to the projection probability of the mixed environment state are at most
$t\min\{1,a/L\}$ and $(1-t)\min\{1,a/c\}$, respectively.
Taking the maximum over all rank-$a$ projections gives
$\lambda(\omega_E(\rho))\prec t\pi_L+(1-t)\pi_c$.
By Schur concavity of entropy and Eq.~\eqref{sm:eq:info},
we obtain the lower bound on the information loss.

Let the Kraus operators of the decoder be $G_j$, and define the amplitude matrices
\[
 A_{ji}=\Tr(\tau G_jF_i),\qquad B_{ji}=\Tr(\eta_{ch_0}G_jF_i).
\]
By Eq.~\eqref{sm:eq:fe},
$F_e(\rho,GF)=\|tA+(1-t)B\|_2^2$.
Since the entanglement fidelity of the first sector is at most one, $\|A\|_2\le1$.
For the second sector, Eq.~\eqref{sm:eq:compression} gives
$\|B\|_2\le1/c$.
To estimate the cross term, consider separately the operator norm of $A$ and the trace norm of $B$.
By the Cauchy--Schwarz inequality and completeness of the decoder,
\[
 \|A\alpha\|^2=\sum_j|\Tr(\tau G_jK)|^2
 \le\Tr(\tau K^\dagger K)\le1/L .
\]
Using the notation $C_i,D_j$ from Eq.~\eqref{sm:eq:compression},
we have $B_{ji}=\Tr(D_j C_i)/(4ch_0)$.
Vectorize $D_j^\dagger$ and $C_i$ separately,
and take the resulting vectors as the columns of matrices $X$ and $Y$, respectively.
Then $4ch_0 B=X^\dagger Y$, and hence
\[
 \|B\|_1\le\frac{\|X\|_2\|Y\|_2}{4ch_0}
 \le\frac{\sqrt{4h_0\cdot4ch_0}}{4ch_0}=\frac1{\sqrt c}.
\]
Here we used $\sum_jD_j^\dagger D_j\le I_{4h_0}$ and
$\sum_iC_i^\dagger C_i=I_{4ch_0}$.
Therefore, the inner product in the cross term satisfies
$|\Tr A^\dagger B|\le\|A\|_\infty\|B\|_1\le1/\sqrt{Lc}$.
Expanding $\|tA+(1-t)B\|_2^2$
yields the fidelity upper bound in Eq.~\eqref{sm:eq:amplitudes}.

\subsection{Bob's optimal protocol}\label{sm:sec:mutual}

Divide the $ch_0$ pairs of levels following the zeroth pair of input levels into $c$ groups in order,
each containing $h_0$ pairs, and label them starting from zero.
In this subsection, $V_j=W_jW_0^\dagger$ acts only on Bob's side,
mapping the zeroth pair of input levels to the $j$-th pair of output levels, where $0\le j<L$.
For $0\le j<c$, let $J_j$ map the $j$-th group of levels in their original order to
the last $h_0$ pairs of output levels. When $j\ge c$, set $J_j=0$.
These partial isometries leave the internal qubits unchanged
and vanish outside their respective specified input subspaces.
Bob's forward and reverse Kraus operators are, respectively,
\begin{equation}
 K_j=V_j/\sqrt L+J_j,\qquad
 M_j=V_j^\dagger+J_j^\dagger/\sqrt c,\qquad 0\le j<L .
 \label{sm:eq:optimal}
\end{equation}
The input subspaces of the two terms in each operator are mutually orthogonal, and so are their image spaces.
The various $V_j$ share the same input subspace, while their outputs occupy different pairs of levels.
The nonzero $J_j$ are exactly the opposite: their input subspaces are mutually orthogonal and their image spaces coincide.
Therefore $\sum_jK_j^\dagger K_j=\sum_jM_j^\dagger M_j=I_B$.
The forward channel with Kraus operators $\{K_j\}$ distributes $\tau$ uniformly over the $L$ pairs of output levels,
while mapping the remaining $c$ groups of input levels to the same output subspace.
The reverse channel with Kraus operators $\{M_j\}$ maps each copy back to the zeroth pair of levels
and distributes the weight of the remaining part uniformly over the original $c$ groups of levels.
In this way, bidirectional conversion is realized without passing the result of the forward operation to the decoder.

On the zeroth pair of input levels, the restriction of $M_iK_j$ is
$\delta_{ij}I_2/\sqrt L$.
On the remaining levels, only $J_i^\dagger J_j/\sqrt c$ contributes to the trace;
when $i,j<c$, its trace is $2h_0\delta_{ij}/\sqrt c$.
Similarly, calculating separately for the two input sectors shows that
the off-diagonal matrix elements of the corresponding environment state are all zero. Therefore
\[
 A=I_L/\sqrt L,\qquad B=(I_c\oplus0)/c^{3/2},\qquad
 \omega_E(\rho)=\operatorname{diag}\big(t\pi_L+(1-t)\pi_c\big).
\]
Both bounds in Eq.~\eqref{sm:eq:amplitudes} are attained simultaneously.\proofend

In Bob's marginal state, each copy has weight $1/L$ of its original weight,
while the weights of the remaining levels increase to $c$ times their original values.
Therefore, the reverse Kraus operators are exactly the Petz recovery operators~\cite{sm:Petz},
namely $M_j=\rho_B^{1/2}K_j^\dagger\sigma_B^{-1/2}$.
Taking $k=1$ gives Eq.~\eqref{eq:coherent} of the main text, and in this case
\begin{equation}
 \mathfrak F(\rho\to\sigma)=\frac{(c+1)^2}{4c^2},\qquad
 \min_{F\in\SEP:\,F(\rho)=\sigma}\Delta_Z(F)=\log_2 c .
 \label{sm:eq:sharp}
\end{equation}
For fixed $k$, Eq.~\eqref{sm:eq:amplitudes} shows that
as $c\to\infty$, $\mathfrak F(\rho\to\sigma)\to 1/(k+1)^2$.
If $k=c$ is taken, then the weight of the entangled sector is $t=1/(c+1)$, and $L=c^c$.
In this case, although both states are full-rank and Bob alone can exactly recover $\rho$,
even if joint decoding is allowed, the optimal fidelity
$(2+2\sqrt{c/L})/(c+1)^2$ still tends to zero as $c\to\infty$.

\subsection{Joint encoding and the two-bit limit}\label{sm:sec:global}

Take $k=1$ and relabel the output pairs of levels by $j+1\pmod{c+1}$;
denote the relabeled state still by $\sigma$.
Let $P_0=\proj{0}$ and $P_{\rm rest}=I_{c+1}-P_0$,
the projections onto the subspaces corresponding to label $0$ and to labels $1,\ldots,c$, respectively.
Let $\omega=I_4/4$ and $d=1/c$. Writing the label first, the two states can be represented as
\[
 \rho=\tfrac12 P_0\otimes\tau+\tfrac1{2c} P_{\rm rest}\otimes\omega,\qquad
 \sigma=\tfrac12 P_0\otimes\omega+\tfrac1{2c} P_{\rm rest}\otimes\tau,\qquad
 \tau=(1-d)\proj{\psi}+d\omega .
\]
The original labeling can be restored by local operations.
Using a joint channel, one can keep all labels unchanged
and only change the states of the two internal qubits.

\smclaim{Theorem S4 (Joint forward loss)}
Among all joint channels on $AB$ that map $\rho$ exactly to $\sigma$,
let $D_c$ denote the minimum information loss of the forward conversion. When $c\ge3$,
\begin{equation}
 2-\log_2(1+3/c)\le D_c\le H(p_c)<2,\qquad
 p_c=\tfrac14(1+3/c,1-1/c,1-1/c,1-1/c).
 \label{sm:eq:jointbound}
\end{equation}
The upper bound also holds for $c=2$. Hence $D_c$ tends to $2$ bits,
and the difference between the minimum information losses under LOCC and under joint operations is $\log_2 c-2+o(1)$.

\tc{Proof.}
Let $P=\proj{\psi}$ and $Q=I_4-P$,
and choose an orthonormal basis $\ket{e_j}$ in $\ran Q$, $1\le j\le3$.
On the two internal qubits, define the operators
\[
 \begin{aligned}
 A_0&=P+\sqrt d\,Q,&
 A_j&=\sqrt{1-d}\,\ket{\psi}\bra{e_j},\\
 B_0&=(4-3d)^{-1/2}P+Q,&
 B_j&=\sqrt{(1-d)/(4-3d)}\,\ket{e_j}\bra{\psi}.
 \end{aligned}
\]
The sums of the corresponding effects of the two sets are $P+dQ+(1-d)Q$ and
$Q+[1+3(1-d)]P/(4-3d)$, both equal to the identity operator.
Since $\tau=[(4-3d)P+dQ]/4$, we have
$\sum_j A_j\omega A_j^\dagger=\tau$,
and $B_j=\omega^{1/2}A_j^\dagger\tau^{-1/2}$, so that
$\sum_j B_j\tau B_j^\dagger=\omega$.

The two sectors share the same Kraus index. Take
\[
 F_j=P_0\otimes B_j+P_{\rm rest}\otimes A_j,\qquad
 R_j=P_0\otimes A_j+P_{\rm rest}\otimes B_j,\qquad 0\le j\le3 .
\]
By the orthogonality of the two sectors, both sets of Kraus operators satisfy the completeness condition,
and $F(\rho)=\sigma$, $R(\sigma)=\rho$.
The whole process does not require any additional record of which sector the system lies in.
Indeed,
$\Tr A_i\omega A_j^\dagger=\Tr B_i\tau B_j^\dagger
=\delta_{ij}(p_c)_i$.
By Eq.~\eqref{sm:eq:info}, $\Delta_Z(F)=H(p_c)<2$,
where the strict inequality follows because $p_c$ is not the uniform distribution.
When $c\ge4$, $\log_2 c\ge2$,
so over this range, the minimum information loss under joint operations is strictly smaller than that under LOCC.

We now prove the lower bound. For an arbitrary encoder realizing the exact conversion,
project its environment onto the one-dimensional subspace spanned by an arbitrary unit vector.
The resulting contraction operator $K$ satisfies $K\rho K^\dagger\le\sigma$.
Arranging the eigenvalues in nonincreasing order, the min--max principle gives
\[
 \lambda_i(K\rho K^\dagger)\le\lambda_i(\sigma),\qquad
 \lambda_i(K\rho K^\dagger)
 =\lambda_i(\sqrt\rho K^\dagger K\sqrt\rho)\le\lambda_i(\rho).
\]
The probability of the above projection is $\Tr K\rho K^\dagger$.
Taking the maximum over all unit vectors gives the upper bound
$\sum_i\min\{\lambda_i(\rho),\lambda_i(\sigma)\}$ for
$\|\omega_E(\rho)\|_\infty$.
When $c\ge3$, the spectra of the two states in nonincreasing order are as follows, with multiplicities in parentheses:
\[
 \begin{aligned}
  \operatorname{spec}(\rho)
  &=\left\{\tfrac{4c-3}{8c}\ (1),\ \tfrac{1}{8c}\ (4c+3)\right\},\\
  \operatorname{spec}(\sigma)
  &=\left\{\tfrac18\ (4),\ \tfrac{4c-3}{8c^2}\ (c),\ \tfrac{1}{8c^2}\ (3c)\right\}.
 \end{aligned}
\]
When $c=3$, the first two eigenvalues of $\sigma$ are equal, with total multiplicity seven.
Taking the smaller entry term by term and summing gives
$1/8+3/(8c)+c/(8c)+3c/(8c^2)=(1+3/c)/4$.
Then $S(\omega_E(\rho))\ge-\log_2\|\omega_E(\rho)\|_\infty$
yields Eq.~\eqref{sm:eq:jointbound}.\proofend

The initial mutual information is
$I_{\rm in}=I(AB{:}Z)=2S(\rho)=4+S(\tau)+\log_2 c$.
After the forward and reverse conversions, $RF(\rho)=\rho$,
and the composite channel requires at most $16$ Kraus operators.
Therefore, by Eq.~\eqref{sm:eq:info},
the information loss $\Delta_Z(RF)$ of the entire round trip is at most $4$ bits.

\subsection{Information loss at finite accuracy}\label{sm:sec:approx}

\smclaim{Proposition S1 (Stability of the locality gap)}
Take the family of Section~\ref{sm:sec:global} with
$\ket\psi=(3\ket{00}+4\ket{11})/5$ and $c\ge2$.
Let $F$ be an arbitrary trace-preserving SEP channel acting on $AB$ satisfying
$\tfrac12\|F(\rho)-\sigma\|_1\le\varepsilon$.
Then for any channel $G$ acting only on $AB$, we have
\begin{equation}
 \Delta_Z(GF)\ge\Delta_Z(F)\ge
 \left(1-\frac{50}{9}\varepsilon-\frac{25}{12c}\right)
 \log_2 c-1 .
 \label{sm:eq:stability}
\end{equation}

\tc{Proof.}
Denote the normalized states on the two input sectors by
$\eta=(P_{\rm rest}/c)\otimes\omega$ and $\tau_0=P_0\otimes\tau$, respectively;
then $\rho=(\tau_0+\eta)/2$. On the output space, consider the projections
\[
 \Pi=P_{\rm rest}\otimes I_4,\qquad P=P_{\rm rest}\otimes\proj{\psi},\qquad Q=\Pi-P .
\]
Let $z=\Tr[\Pi F(\eta)]$. Since $\eta$ is separable,
$F(\eta)$ remains separable between Alice and Bob.
Even after any output label on Bob's side is selected, the corresponding conditional state remains separable.
Applying the Cauchy--Schwarz inequality in the Schmidt basis shows that
the squared modulus of the overlap of any normalized product vector with $\ket\psi$
is at most the square of the largest Schmidt coefficient, namely $16/25$.
Using convexity and then summing over the $c$ labels gives
$\Tr[P F(\eta)]\le(16/25)z$.
This estimate remains valid even if $F(\eta)$ has coherence between different labels.
Since $0\le Q\le I$ and the two input sectors have equal weights, we have
\[
 \frac{9}{50}z\le\frac12\Tr[QF(\eta)]\le\Tr[QF(\rho)]
 \le\Tr(Q\sigma)+\varepsilon
 =\frac{3}{8c}+\varepsilon .
\]
The last equality uses $\langle\psi|\tau|\psi\rangle=1-3/(4c)$.
Therefore $z\le (50/9)\varepsilon+25/(12c)$.

Dephasing between the two sectors averages the identity channel and
conjugation by $2\Pi-I$, so it cannot decrease entropy.
Bounding each conditional entropy by the logarithm of the corresponding dimension gives
\[
 S(F(\eta))\le h_2(z)+z\log_2(4c)+(1-z)\log_2 4
              =2+z\log_2 c+h_2(z),
\]
where $h_2$ is the binary entropy.

Taking $t=1/2$ in the two-sector inequality in the proof of Corollary~S1 gives
$\Delta_Z(F)\ge S(\eta)-S(F(\eta))$.
Since $S(\eta)=2+\log_2 c$, we have
$\Delta_Z(F)\ge(1-z)\log_2 c-h_2(z)$.
Substituting the above upper bound on $z$ and using $h_2(z)\le1$
yields the inequality for $F$ in Eq.~\eqref{sm:eq:stability}.
The inequality for $GF$ follows directly from the data-processing inequality.\proofend

Since $I_{\rm in}=\log_2 c+O(1)$,
any sequence of encoders $\{F_c\}$ satisfying the above condition satisfies
$\liminf_{c\to\infty}\Delta_Z(F_c)/I_{\rm in}\ge
1-50\varepsilon/9$.
Therefore, for any fixed $0\le\varepsilon<9/50$,
the information-loss gap between SEP encoding and the joint encoding scheme in Section~\ref{sm:sec:global}
tends to infinity as $c\to\infty$.
This conclusion still holds even if one further requires $\tfrac12\|G(F(\rho))-\rho\|_1\le\varepsilon$.

\section{Exceptional eigenbases}\label{sm:sec:exception}

\tc{Reversing the roles of input and target.}
In the example of Eq.~\eqref{eq:example} in the main text,
the eigenvalues of $32\sigma$ are $5,4,1$, with multiplicities $2,4,6$, respectively.
By Eq.~\eqref{eq:ranks}, we have $r_\sigma=12$ and $s_\sigma=6$.
Therefore, when $\sigma$ is taken as the input state, neither of the two conditions in Eq.~\eqref{eq:criteria} is satisfied,
yet $\rho$ is still a reversible target state, and the two states have different spectra.
This shows that $\sigma$ belongs to the exceptional set on its spectral orbit.

\tc{Nondegenerate spectrum.}
Consider the state $\rho$ in a $2\times3$ system.
Ordering the basis vectors as $(00,01,10,11)\oplus(02,12)$, its matrix representation is
\begin{equation}
 22\rho=
 \begin{pmatrix}7&0&0&4\\0&1&0&0\\0&0&2&0\\4&0&0&5\end{pmatrix}
 \oplus\diag(3,4).
 \label{sm:eq:special}
\end{equation}
The eigenvalues of $22\rho$ are $1,2,3,4,6\pm\sqrt{17}$,
all positive and pairwise distinct.
The first block of $\rho^\Gamma$ has a principal minor
$(1\cdot2-4^2)/22^2<0$, so $\rho$ is entangled.

Let $P$ be the projection onto the subspace spanned by the first two levels on Bob's side, and let $Q=I-P$.
Bob performs the projective measurement $\{P,Q\}$ and informs Alice of the outcome using one bit.
If the outcome is $Q$, Alice applies the bit flip $X$ to her qubit.
The corresponding product Kraus operators are $I\otimes P$ and $X\otimes Q$.
This channel leaves the first block unchanged and only interchanges the populations of $\ket{02}$ and $\ket{12}$ in the second block.
Applying the same channel once more restores $\rho$,
without using the message communicated during the first conversion.
Before and after the conversion, the two states have the same spectrum, but the eigenvalues of Alice's marginal state
multiplied by $22$ change from $(11,11)$ to $(12,10)$,
so the two states are not LU equivalent.

In this example, $I\otimes Q$ commutes with $\rho$.
For this nondegenerate spectrum, we have $q=5\ge p=2$.
Therefore, for almost all eigenbases, no such nontrivial local projection exists (Lemma~S4),
and for almost all entangled input states with this spectrum,
all reversible target states are LU equivalent to the input state (Theorem~S1).

\let\label\SMfrontlabel

\end{document}